\documentclass[11.5pt,11pt]{article}
\usepackage{amsfonts}
\usepackage{amssymb}
\usepackage{amsmath}
\usepackage{graphicx}
\usepackage[hypertexnames=false,colorlinks=true,linkcolor=blue,citecolor=blue,urlcolor=blue]{hyperref}
\usepackage{url}
\usepackage{url}

\newtheorem{lemma}{Lemma}

\newtheorem{proposition}{Proposition}
\newtheorem{remark}{Remark}

\newenvironment{proof}[1][Proof]{\textbf{#1.} }{\  \rule{0.5em}{0.5em}}
\makeatletter
\renewcommand{\@biblabel}[1]{}
\makeatother
\begin{document}

\title{Managing Skills and Signals: \\
Firm Training with Career-Concerned Workers\thanks{%
We thank Atila Abdulkadiro\u{g}lu, Attila Ambrus, Jamie Choi, Yangfang Wang,
and participants at the Duke Labor and Theory Lunches, the Triangle Theory
Workshop (NC State), the Carlos III Micro Retreat, and seminars at Bilkent,
Cornell, Sabanc{\i }, St.~Gallen, and Toulouse for their comments.
Name-Correa gratefully acknowledges support from the Spanish Ministry for
Science and Innovation (Grant RYC2021-032299-I). All errors are ours.}}
\author{Alvaro J. Name-Correa \\
Department of Economics\\
Universidad Carlos III\\
Calle Madrid 126 \\
28903, Getafe, Spain\\
E-mail: anamecor@eco.uc3m.es \and Huseyin Yildirim \\
Department of Economics\\
Duke University\\
Box 90097\\
Durham, NC 27708, USA\\
E-mail: yildirh@econ.duke.edu}
\maketitle

\begin{abstract}
We study how firms allocate training between core skills, which are shared
across workers, and idiosyncratic skills, which differentiate them. Trained
workers compete for a promotion that yields an immediate raise and signals
skill to outside employers, creating career concerns. Core training raises
average skill and levels the contest, but makes promotion less informative
about relative skill, dampening career incentives. This skill--incentive
tradeoff offers new rationales for voluntary certification, firm-sponsored
general training, and up-or-out contracts. Monopsonistic firms certify their
training mix to amplify career concerns, sometimes excessively. When effort
responds sufficiently to incentives, they make idiosyncratic skills general;
otherwise, they keep them firm-specific and dismiss nonpromoted workers. In
both cases, core skills remain firm-specific. Firms competing for workers
promise larger raises and more core training, certify efficiently, and make
core skills general. Asymmetric performance information shifts training
toward idiosyncratic skills.\medskip


\end{abstract}

\section{Introduction}

\label{sec1}

\baselineskip18ptFirm-sponsored training has received considerable attention
(see Acemo\u{g}lu and Pischke \hyperlink{bib3}{1999a} and Black et al. 
\hyperlink{bib12}{2023} for surveys). Less studied is its mix: the
allocation between \emph{core} skills, common to all workers, and \emph{%
idiosyncratic} skills, which distinguish them.\footnote{%
Our distinction between core and idiosyncratic skills differs from the
general versus firm-specific classification: the former concerns whether
skills are common across workers, the latter whether they transfer across
employers.} Prominent programs combine both. \href{https://corporate.walmart.com/news/2023/04/28/walmart-to-provide-leadership-training-to-thousands-of-store-managers-across-the-country-this-year}%
{Walmart's Manager Academy} pairs a week-long leadership course with six
months of individualized mentorship. Likewise, \href{https://hiring.amazon.com/why-amazon/career-advancement}%
{Amazon's Technical Academy} and \href{https://leap.microsoft.com}{%
Microsoft's LEAP Program} pair standardized software-development curricula
with extended, project-based supervision.\footnote{%
Similar mixes arise across industries: mandatory financial-modeling
workshops and industry specializations in consulting, lab-safety training
and advanced biotech modules in pharmaceuticals, and common rotations and
individually negotiated subspecialty training in medical residencies.}

Trained workers typically compete for a limited number of higher-level
positions, such as regional leadership roles at Walmart or
software-engineering roles at Amazon. Being more standardized across
cohorts, core training raises average skill more effectively and predictably
than idiosyncratic training.\footnote{%
This is consistent with evidence that structured programs produce sizable
gains: a randomized week-long training program raised call-center
performance by 10 percent (De Grip and Sauermann \hyperlink{bib17}{2012}),
and classroom training shows higher productivity returns than on-the-job
training (Dostie \hyperlink{bib20}{2013}). The effects of mentorship, by
contrast, vary across trainees and mentors: in a sales-firm experiment,
mentoring raised the sales of new hires who would have opted out but hardly
those of volunteers (Sandvik et al. \hyperlink{bib45}{2026}), and in police
field training, the assigned trainer's conduct carries over to the recruit's
for about two years (Adger et al. \hyperlink{bib5a}{2026}).} Because it is
common to all trainees, it also levels the promotion contest, strengthening
the usual prize incentive from an immediate wage gain, but makes promotion
less informative about relative skill, dampening the career incentive from
future market-based wage adjustments.\footnote{%
A recent Pew survey finds that 65 percent of employed U.S. adults described
their current job as either a career (50 percent) or a stepping stone to one
(15 percent) (Lin et al. \hyperlink{bib37a}{2024}).} Choosing the training
mix thus involves a skill--incentive tradeoff.

We study how a firm optimally resolves this tradeoff and revisit two classic
questions in human capital theory: Will firms voluntarily certify their
training mix, and should they? And will they make training general or
specific? We then explore how competition affects the answers.

In our baseline, a single training firm---or one of the few---hires two ex
ante identical workers, sponsors their training, and promises a fixed raise
to the better performer, as in Lazear and Rosen (\hyperlink{bib37}{1981}).
Following Holmstr\"{o}m (\hyperlink{bib30}{1982/1999}), output depends on
post-training skill, unobservable effort, and noise, and skill is unknown to
all parties, including the workers. As in Waldman (\hyperlink{bib48}{1984}),
outside employers observe only the promotion outcome and bid for each
worker; the firm may retain either by matching the bid. To isolate
incentives from information rents, information is symmetric in the baseline:
the firm, too, can only rank outputs.

Because core training boosts the prize incentive but dampens the career
incentive, equilibrium effort typically peaks at an interior mix. Valuing
skill as well as effort, the firm chooses more core training than would
maximize effort alone. Given this skill--incentive tradeoff, the firm
voluntarily certifies its training mix: certification helps outside
employers better interpret promotions and tailor wage offers, amplifying
career incentives. Without it, the firm would covertly add core content,
raising average skill, a gain that the market, unable to observe the change,
would not bid for. Therefore, the unique no-certification equilibrium has
pure core training, which maximizes average skill but, by removing career
concerns, elicits less effort. Since the firm could replicate this outcome
by certifying the training mix, it prefers to certify, strictly so when its
optimal mix is interior.

Certification may, however, be socially excessive: when core skill gains are
large, a planner prefers no certification, which yields higher skill and
lower effort costs. In the prevailing view, firms capture the returns to
training only when frictions---especially asymmetric information---limit
outside wage competition (e.g., Katz and Ziderman \hyperlink{bib32}{1990};
Acemo\u{g}lu and Pischke \hyperlink{bib2}{1998}), and they oppose
certification to keep the information rents. Our firm certifies precisely to
remove the asymmetry and amplify career concerns. Consistent with this,
employers such as Walmart, Amazon, and McDonald's have their corporate
training certified and partner with colleges to award academic credit for
it, aiming to improve employees' motivation and career prospects (\href{https://hrgrapevine.com/us/content/article/2024-09-04-walmart-mcdonalds-offer-college-credits-for-corporate-learning-should-your-company-do-the-same}%
{Broomfield 2024}).

Career concerns likewise rationalize general (transferable) training,
complementing the friction-based explanations that followed Becker (%
\hyperlink{bib11}{1964}). When effort responds strongly to incentives, the
firm makes idiosyncratic skills general. Transferability widens the gap
between outside offers to promoted and nonpromoted workers, amplifying
career incentives. When effort responds weakly, however, the firm keeps
idiosyncratic skills firm-specific to select between workers. Outside offers
then hardly reflect the promotion outcome: the firm retains the promoted
worker for less than he is worth to it and dismisses the nonpromoted worker,
whom the market values more than the firm does. The result is an \emph{%
up-or-out} policy. In either case, the firm keeps core skills firm-specific,
since making them transferable would raise outside offers without improving
incentives.\footnote{%
For example, Walmart's and Amazon's academies teach company operations
in-house, while their tuition programs, \href{https://one.walmart.com/LiveBetterU}%
{Live Better U} and \href{https://www.aboutamazon.com/news/workplace/career-choice-free-education-for-amazon-employees}%
{Career Choice}, pay for degrees and certificates of the employee's own
choosing at outside institutions.}

When workers are scarce, Bertrand competition in contracts leads training
firms to maximize match surplus and pass their profit on to workers through
upfront payments. In effect, they offer the training design that workers
themselves would commit to before competing for promotion. Internalizing
workers' effort costs, they offer more core training than a firm with
monopsony power would, trading effort for skill. Competition need not
eliminate idiosyncratic training: because effort is undersupplied, the
career incentives it provides still raise match surplus when core skill
gains are small. Moreover, competing firms certify exactly when a planner
would and make core skills transferable. We thus attribute
over-certification and firm-specific core skills to monopsony power.

Finally, we give the firm private information about performance, a classic
friction behind firm-sponsored training. Adverse selection then yields an
information rent and widens the promotion wage gap, and training becomes
more idiosyncratic under either market structure.

\medskip\noindent \textit{Related literature.} Since Becker (\hyperlink{bib11}%
{1964}), a rich literature has asked why firms sponsor general training. One
strand emphasizes labor market frictions, such as search costs and imperfect
competition, which compress wages and let firms capture returns on
transferable skills (Acemo\u{g}lu \hyperlink{bib1}{1997}; Acemo\u{g}lu and
Pischke \hyperlink{bib3}{1999a}, \hyperlink{bib4}{b}). A second invokes
asymmetric information: outside firms may not observe training content or
quality (Katz and Ziderman \hyperlink{bib32}{1990}; Chang and Wang 
\hyperlink{bib14}{1996}) or worker ability (Greenwald \hyperlink{bib28g}{1986%
}; Acemo\u{g}lu and Pischke \hyperlink{bib2}{1998}; Bar-Isaac and L\'{e}vy 
\hyperlink{bib10}{2025}), which limits poaching, and training at a low wage
can screen for ability (Autor \hyperlink{bib8}{2001}). A third highlights
complementarities between general and firm-specific investments (Stevens 
\hyperlink{bib46}{1994}; Balmaceda \hyperlink{bib9}{2005}; Kessler and L\"{u}%
lfesmann \hyperlink{bib33}{2006}) or derives firm-specificity from the
weights firms attach to general skills (Lazear \hyperlink{bib36a}{2009}) or
from the organization in which skills are deployed (Deming et al. \hyperlink{bib17b}%
{2026}). This work varies training content along the dimension of skill
transferability across employers. We vary it by whether it is common across
workers or tailored to each worker. In doing so, we offer a new rationale
for voluntary certification and firm-sponsored general training under career
concerns.

Our model also combines three literatures: promotions as incentives,
promotions as signals, and career concerns. Internal promotion is a
rank-order tournament with a fixed wage increase \`{a}~la Lazear and Rosen (%
\hyperlink{bib37}{1981}) (see also Green and Stokey \hyperlink{bib28}{1983};
Nalebuff and Stiglitz \hyperlink{bib43}{1983}; and Prendergast \hyperlink{bib44p}%
{1999} for a survey). Performance depends partly on unknown ability, which
the firm manages through training. Promotion is also a public signal of
ability, as in Waldman (\hyperlink{bib48}{1984}), where a privately informed
firm promotes too few workers to limit the outside offers it must match (see
Mukherjee \hyperlink{bib42m}{2008} for general disclosure policies). When
the wage gain from this signal serves as the tournament prize (Z\'{a}bojn%
\'{\i}k and Bernhardt \hyperlink{bib52}{2001}), Waldman (\hyperlink{bib48b}{%
2013}) speaks of market-based tournaments and calls for models that combine
them with committed prizes, as in Lazear and Rosen (\hyperlink{bib37}{1981}%
). Ours is one: effort responds both to a committed raise and to the outside
offers a promotion attracts. Our firm promotes the better performer, and
promotion signals ability even though learning is symmetric, as in the
career-concerns model of Holmstr\"{o}m (\hyperlink{bib30}{1982/1999}),
extended by Dewatripont et al. (\hyperlink{bib18}{1999a}, \hyperlink{bib19}{b%
}). The difference is that career incentives here arise from the ranking of
multiple agents competing for the market's attention. Section~\ref{sec6}
introduces an informational advantage for the incumbent and shows that it
reinforces the firm's preference for idiosyncratic training.

Our paper also relates to work combining career concerns with relative
performance evaluation. Meyer and Vickers (\hyperlink{bib38c}{1997}) show
that comparing agents' outputs sharpens explicit incentives but weakens
implicit ones when abilities are more correlated than the noise in measured
performance. They note that \textquotedblleft hiring and training
policies\textquotedblright\ can \textquotedblleft affect the
correlations\textquotedblright\ between employees' abilities (p.~550), but
treat them as parameters; our training mix is that choice. In a tournament
setting, Mikl\'{o}s-Thal and Ullrich (\hyperlink{bib40}{2015}) show that
equilibrium effort is single-peaked in the precision of beliefs about
ability when promotion is awarded on posterior reputations. Under the
output-based rank-order promotion we study, single-peakedness instead
reflects an endogenous career prize: the market pays for promotion only
insofar as it is informative, and pure core training eliminates the career
prize while leaving the explicit raise intact.\footnote{%
Mikl\'{o}s-Thal and Ullrich (\hyperlink{bib40}{2015}, Section 1.3) analyze
rank-order promotion with an exogenous prize and find effort monotone in
precision when prior winning chances are symmetric, as they are here. Their
marginal return coincides with the first term of (\ref{FOC_i}), which alone
is maximized at $\lambda =1$; our interior peak requires the second, career,
term.} A similar interaction between prize and career incentives arises in
Name-Correa and Yildirim (\hyperlink{bib44}{2024}) and Ferrer and Okulicz (%
\hyperlink{bib24}{2026}). These papers take the informativeness of the
contest as given, whereas our focus is the skill management decision that
also determines it.

In contest theory, more symmetric contestants typically compete harder, so
that leveling the playing field maximizes total effort and lends support to
policies such as affirmative action (see Dechenaux et al. \hyperlink{bib16}{%
2015} and Chowdhury et al. \hyperlink{bib15}{2023} for surveys, and Fu and
Wu \hyperlink{bib25}{2020}, Drugov and Ryvkin \hyperlink{bib22}{2025}, and
Kirkegaard \hyperlink{bib34}{2025} for qualifications). Our contestants are
ex ante symmetric, yet the designer may create ex post heterogeneity through
idiosyncratic training. Because skills are unobserved when effort is chosen,
this heterogeneity acts as noise, which ordinarily lowers effort; here it
also creates the career prize, and leveling skills would eliminate it.

Finally, the training mix can be viewed as information design (Kamenica and
Gentzkow \hyperlink{bib31k}{2011}; see Bergemann and Morris \hyperlink{bib11b}%
{2019} for a survey): it sets how much a promotion reveals about ability.
Our firm, however, shapes the signal through a productive input that also
affects skill and effort, and its optimal mix neither maximizes nor
minimizes what the market learns.

The remainder of the paper is organized as follows. Section~\ref{sec2}
presents the baseline model with a single training firm. Section~\ref{sec3}
characterizes equilibrium effort, participation, and the firm's optimal
training mix. Section~\ref{sec4} examines the firm's incentives to certify
its training mix and to make skills general. Section~\ref{sec5} introduces
competition among training firms and endogenizes the promotion raise, and
Section~\ref{sec6} gives the firm private information about performance.
Section~\ref{sec7} concludes. Appendix A collects the proofs, Appendix B
presents additional results, and Appendix C extends the main forces beyond
normal distributions.

\section{The baseline model: a single training firm}

\label{sec2}

The baseline features one training firm and two ex ante identical workers.%
\footnote{%
Section~\ref{sec5} shows that this case is equivalent to a market with more
two-worker cohorts than vacancies.} The firm is a monopsonist in hiring
trainees, but outside employers can poach trained workers. All parties are
risk-neutral, and workers have limited liability. The game lasts two
periods, $t=1,2$, preceded by contracting at $t=0$, and there is no
discounting; the timing is summarized at the end of the section.

\medskip\noindent \textit{Contract and training.} At $t=0$, the firm
publicly offers each worker an upfront payment $T\geq 0$ (a signing bonus or
guaranteed pay during training), firm-sponsored training, and a promotion
opportunity with the raise $v>0$. Training augments initial skill $\theta
_{0}$: worker $i$'s post-training skill is%
\begin{equation}
\theta _{i}=\theta _{0}+\lambda \mathcal{C}+(1-\lambda )\eta _{i}\text{,}
\label{Post_training_skill}
\end{equation}%
where $\mathcal{C}$ and $\eta _{i}$ denote the core (shared) and
idiosyncratic (worker-specific) skills acquired through training, and $%
\lambda \in \lbrack 0,1]$ is the share of a unit resource allocated to core
training.\footnote{%
We abstract from complementarities between the two types of training. If
idiosyncratic training builds on the core skill acquired, say $\theta
_{i}=\theta _{0}+\lambda \mathcal{C}+(1-\lambda )(\eta _{i}+\beta \lambda 
\mathcal{C})$ with $\beta >0$, the extra skill is common to both workers and
changes only the average skill gain from training, not the incentive effects
of the mix that drive our results.} To focus on the training mix, we take
total training resources as given and assume training is delivered by
external providers or technologies. While $\theta _{0}$ is fixed,\footnote{%
Fixing $\theta _{0}$ isolates training-induced skill heterogeneity.
Uncertainty in $\theta _{0}$ would only set a baseline for career
incentives, without new insights.} training outcomes are uncertain and
normal,\footnote{%
Normality, standard in career-concerns models, yields closed forms for the
incentive terms and the thresholds below. Appendix C shows that the
underlying forces hold for a broad class of distributions.} $\mathcal{C}\sim
N(m_{\mathcal{C}},\sigma _{\mathcal{C}}^{2})$ and $\eta _{i}\sim N(m_{\eta
},\sigma _{\eta }^{2})$, with $\mathcal{C}$, $\eta _{1}$, and $\eta _{2}$
mutually independent. Hence%
\begin{equation}
\theta _{i}\sim N\left( m_{\theta }(\lambda ),\sigma _{\theta }^{2}(\lambda
)\right) \text{, \ \ \ \ }m_{\theta }(\lambda )=\theta _{0}+m_{\eta
}+\lambda (m_{\mathcal{C}}-m_{\eta })\text{.}  \label{theta_i}
\end{equation}%
We assume $m_{\mathcal{C}}>m_{\eta }\geq 0$ and $\theta _{0},\sigma _{\eta
}>0$, $\sigma _{\mathcal{C}}\geq 0$: core training (mandatory workshops,
say), being standardized and refined across cohorts, raises average skill
more than idiosyncratic training (electives or one-on-one mentoring).
Moreover, core training differentiates workers less than idiosyncratic
training. For simplicity, we take the core skill to be common to both. As is
standard in career-concerns models, post-training skill $\theta _{i}$ is
unknown to all parties, including the worker himself.

\medskip\noindent \textit{Tournament and output.} After training, workers
may leave freely, and skills are fully transferable across employers. Those
who stay compete for the promotion: worker $i$ chooses unobservable effort $%
x_{i}\in \mathbb{R}_{+}$ at cost $c(x_{i})$, and the better performer wins
the raise $v$, paid upon promotion. Promotion has no allocative role in the
baseline; Section~\ref{sec3_3} discusses one.

\begin{description}
\item[\textbf{Assumption 1.}] $c^{\prime }(x)>0$ for $x>0$, $c^{\prime
\prime }(x)>0$, with $c(0)=c^{\prime }(0)=0$ and $c^{\prime }(\infty
)=\infty $.
\end{description}

The boundary cost conditions ensure positive, finite equilibrium effort.
Period-1 output is the sum of skill, effort, and normal noise, as in Holmstr%
\"{o}m (\hyperlink{bib30}{1982/1999}):%
\begin{equation}
y_{i}=\theta _{i}+x_{i}+\varepsilon _{i}\text{, \ \ }\varepsilon _{i}\sim
N(0,\sigma _{\varepsilon }^{2})\text{,}  \label{Output_i}
\end{equation}%
with noise independent across workers and of skills. We omit the time index
for brevity, since period 2 is the last period and workers exert no effort
then.

The firm can only rank period-1 outputs and promotes the better performer;
outside employers observe the promotion---a public change of title---which,
with two workers, conveys the same ranking. We keep performance information
symmetric between the firm and the market to rule out information rents;
Section~\ref{sec6} considers privately observed outputs.\footnote{%
Nonetheless, the firm's coarse performance information is not without merit:
in large organizations, promotion and retention decisions are made above the
supervisor, on the basis of relative ratings rather than raw performance
(Demer\'{e} et al. \hyperlink{bib17a}{2019}), and Malcomson (\hyperlink{bib38m}%
{1984}) shows that rank-order rewards are what a firm can commit to when
performance is unverifiable.} Promotion is the firm's only incentive device,
as in Lazear and Rosen (\hyperlink{bib37}{1981}), and we take $v$ as given
in the baseline.\footnote{%
Weaver (\hyperlink{bib51}{2019}) documents that promotional raises are
typically tied to standardized pay bands or job grades---often 7 to 12
percent when moving up a grade---rather than tailored to each cohort. Access
is nonetheless competitive, since not all employees are promoted.} Promotion
costs the firm $\kappa v$, with $\kappa \geq 1$; the wedge $(\kappa -1)v$
may capture benefit loading and other costs of a raise that the winner does
not receive as pay. Since $v$ is fixed, $\kappa $ plays no role until
Section~\ref{sec5}, where the firm chooses $v$.

\medskip\noindent \textit{Labor market.} Hiring takes place at $t=0$, so a
worker outside a training program earns nothing in period 1 and is hired in
period 2 at his expected skill: $\theta _{0}$ if he declines the offer, and $%
m_{\theta }(\lambda )$ if he leaves after training. Retained workers are
likewise bid up to their expected skill given promotion status. Offers are
binding once made, whether by outside employers or by the firm, and the firm
retains a worker by matching the outside offer. We take $\theta _{0}$ large
enough that these offers exceed workers' existing pay, $v$ for the promoted
worker and zero for the other, so that retention requires matching the
market and the firm earns zero period-2 profit. The firm's rent thus arises
solely from period-1 output, and the training design is chosen to maximize
it.

\medskip\noindent \textit{Timing.} The game unfolds as follows:

\begin{itemize}
\item $t=0$ \textbf{(Contracting):} The firm commits to a training mix $%
\lambda $ and offers a contract (upfront payment $T$, firm-sponsored
training, promotion raise $v$). Workers accept or reject. Those who reject
are hired in period 2 at $\theta _{0}$.

\item $t=1a$ \textbf{(Training \& Exit):} Training is delivered. Workers
simultaneously and irreversibly decide whether to stay; those who leave are
hired in period 2 at $m_{\theta }(\lambda )$.

\item $t=1b$ \textbf{(Effort \& Promotion):} Workers who stay choose effort.
Output is realized, and the better performer wins the raise $v$.

\item $t=2$ \textbf{(Retention):} Outside employers observe promotions and
offer expected-skill wages, which the firm may match to retain workers.
\end{itemize}

\section{Analysis}

\label{sec3}

We solve the game by backward induction: from effort at $t=1\mathrm{b}$
(Section~\ref{sec3_1}), to the exit decision at $t=1\mathrm{a}$ (Section~\ref%
{sec3_2}), and finally to the firm's training design at $t=0$ (Section~\ref%
{sec3_3}).

\subsection{Equilibrium in the tournament}

\label{sec3_1}

Suppose both workers stay after training and enter the tournament at $t=1%
\mathrm{b}$. We restrict attention to equilibria in pure effort strategies.
Because efforts are unobservable, workers anticipate that the market will
hold beliefs $\mathbf{x}^{\ast }=(x_{1}^{\ast },x_{2}^{\ast })$ and, at $t=2$%
, offer wages equal to expected period-2 output, which equals expected
skill, conditional on the outcome:%
\begin{equation}
w_{i}^{+}=\mathbb{E}[\theta _{i}\,|\,y_{i}^{\ast }-y_{-i}^{\ast }>0]\text{ \
\ \ and \ \ }w_{i}^{-}=\mathbb{E}[\theta _{i}\,|\,y_{i}^{\ast }-y_{-i}^{\ast
}<0]\text{,}  \label{Career_wage}
\end{equation}%
where $y_{i}^{\ast }=\theta _{i}+x_{i}^{\ast }+\varepsilon _{i}$, and the
superscripts $+$ and $-$ denote promotion and nonpromotion, respectively. In
equilibrium, $x_{i}^{\ast }$ maximizes worker $i$'s expected payoff at $t=1%
\mathrm{b}$ given his coworker's effort and these wages:%
\begin{equation}
u_{i}=\Pr \{y_{i}-y_{-i}^{\ast }>0\}\left( v+w_{i}^{+}\right) +\Pr
\{y_{i}-y_{-i}^{\ast }<0\}w_{i}^{-}-c(x_{i})\text{.}  \label{u_i_max}
\end{equation}%
The first-order condition reads%
\begin{equation}
\frac{\partial \Pr \{y_{i}^{\ast }-y_{-i}^{\ast }>0\}}{\partial x_{i}}\left(
v+w_{i}^{+}-w_{i}^{-}\right) =c^{\prime }(x_{i}^{\ast })\text{.}
\label{FOC_i_0}
\end{equation}%
Effort raises the chance of winning both the immediate raise $v$ and the
market wage premium $w_{i}^{+}-w_{i}^{-}$ that promotion carries, which we
call the \emph{career premium}.\footnote{%
Awarding the entire raise to the winner is optimal; see Proposition B2 in
Appendix B.}

\begin{lemma}
If $c^{\prime \prime }(x)\geq \frac{1}{\sqrt{2e}\,\sigma _{\varepsilon }}%
\left( \frac{v}{2\sqrt{\pi }\,\sigma _{\varepsilon }}+\frac{1}{\pi }\right) $
for all $x\geq 0$, the promotion tournament has a unique pure-strategy
equilibrium.
\end{lemma}

The condition makes each worker's payoff strictly concave in his own effort;
it requires the effort cost to be sufficiently convex relative to output
noise. Since workers are ex ante identical, the unique equilibrium is
symmetric, and we denote effort by $x^{\ast }(\lambda )$. Market wages in
period 2 reduce to: 
\begin{equation}
w^{\pm }=m_{\theta }(\lambda )\pm q(\lambda )\text{,}  \label{w_i_n_2}
\end{equation}%
where%
\begin{equation}
h(\lambda )\equiv \frac{1}{2}\mathrm{Var}(\theta _{1}-\theta
_{2})=(1-\lambda )^{2}\sigma _{\eta }^{2}\text{ \ \ and \ \ }q(\lambda
)\equiv \frac{h(\lambda )}{\sqrt{\pi }\sqrt{h(\lambda )+\sigma _{\varepsilon
}^{2}}}\text{.}  \label{h_func}
\end{equation}

Eq.~(\ref{w_i_n_2}) implies a reputational gain $q(\lambda )$ upon promotion
and an equal loss otherwise. Since workers acquire identical core skills, $%
h(\lambda )$ measures the skill heterogeneity due to idiosyncratic training.
Greater skill heterogeneity makes promotion more informative about relative
skill, raising the reputational stakes. Pure core training, $\lambda =1$,
shuts down this signaling channel and leaves a pure Lazear--Rosen contest;
it also maximizes mean skill. For $\lambda <1$, the loser's wage falls below
the outside option $m_{\theta }(\lambda )$, implying that, unlike in Lazear
and Rosen (\hyperlink{bib37}{1981}), limited liability no longer guarantees
participation in the tournament; Section~\ref{sec3_2} examines this
constraint.

Substituting (\ref{w_i_n_2}) into (\ref{FOC_i_0}), the first-order condition
becomes%
\begin{equation}
\underset{\rule{0pt}{10pt}\text{prize incentive}}{p(\lambda )\,v}+\underset{%
\rule{0pt}{10pt}\text{career incentive}}{2\,p(\lambda )\,q(\lambda )}%
=c^{\prime }(x^{\ast })\text{,}  \label{FOC_i}
\end{equation}%
where $p(\lambda )\equiv 1/(2\sqrt{\pi }\sqrt{h(\lambda )+\sigma
_{\varepsilon }^{2}})$ is the marginal probability of winning in (\ref%
{FOC_i_0}). As $h(\lambda )$ increases, $p$ decreases, since winning becomes
more about skill than effort, while $q$ increases, since promotion becomes
more informative about relative skill.\footnote{%
Unless noted otherwise, ``increasing'' and ``decreasing'' are understood in
the weak sense.} Because $q$ rises proportionally faster than $p$ falls,
their product rises. Overall, as the firm reduces core training (a lower $%
\lambda $), the prize incentive, $pv$, weakens and the career incentive, $2pq
$, strengthens.\footnote{%
The monotonicity of $p$ and $q$ does not depend on normality (see Appendix
C).} The next result formalizes this tension (see Figure 1).

\begin{lemma}
Equilibrium effort $x^{\ast }(\lambda )$ is single-peaked in $\lambda $.
\end{lemma}

The extremes of (\ref{FOC_i}) explain the peak: $\lambda =0$ maximizes
career incentives by differentiating skills, while $\lambda =1$ maximizes
prize incentives by rewarding superior effort. Let%
\begin{equation*}
\lambda _{x}^{o}\equiv \arg \max_{\lambda }x^{\ast }(\lambda )
\end{equation*}%
denote the effort-maximizing training mix.

\begin{figure}[tbp]
\centering
\includegraphics[width=\textwidth]{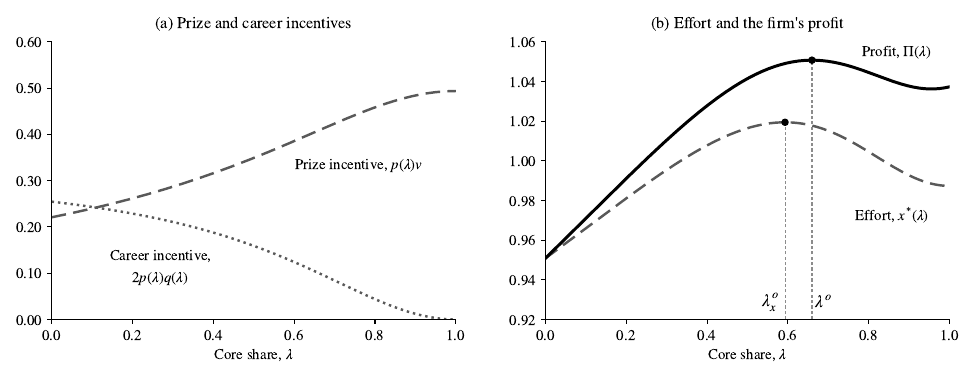}
\par
\medskip
\par
\textbf{Figure 1:} The Optimal Training Mix
\par
\smallskip
\par
{\small Note: $\sigma _{\varepsilon }=1$, $\sigma _{\eta }=2$, $v=1.75$, $%
c(x)=x^{2}/4$, $m_{\eta }=0$, and $m_{\mathcal{C}}=0.05$. Profit is shown up
to a constant.}
\end{figure}

\begin{description}
\item[Assumption 2.] $\dfrac{4\sigma _{\varepsilon }^{2}}{\sqrt{\pi }\sqrt{%
\sigma _{\eta }^{2}+\sigma _{\varepsilon }^{2}}}<v<\dfrac{4\sigma
_{\varepsilon }}{\sqrt{\pi }}$.
\end{description}

Under Assumption 2, $\lambda _{x}^{o}\in (0,1)$, and equilibrium effort is
inefficiently low, $c^{\prime }(x^{\ast })<1$.

\begin{description}
\item[Assumption 3.] $c^{\prime \prime }(x)\geq K\equiv \dfrac{3}{\pi \sqrt{%
2e}\,\sigma _{\varepsilon }}$ for all $x\geq 0$.
\end{description}

Assumption 3 implies the condition of Lemma 1 for every admissible raise; we
maintain Assumptions 1--3 throughout.\footnote{%
Together with Assumption 1, Assumption 3 is satisfied by the cost family $%
c(x)=\frac{K}{2}x^{2}+g(x)$ with $g$ convex and $g(0)=g^{\prime }(0)=0$,
which includes quadratic cost $kx^{2}/2$ with $k\geq K$, its sums with
convex terms such as $x^{p}/p$ for $p>1$, and $e^{ax}-1-ax$ with $a^{2}\geq
K $.\label{fn_cost}}

\subsection{Participation in the tournament}

\label{sec3_2}

By iterated expectations, a worker's expected period-2 wage equals mean
skill, $m_{\theta }(\lambda )$. Hence, from (\ref{u_i_max}), a worker who
stays, anticipating that his coworker also stays, obtains expected utility%
\begin{equation}
U(\lambda ,T)=T+m_{\theta }(\lambda )+\frac{v}{2}-c(x^{\ast }(\lambda ))%
\text{.}  \label{U_def}
\end{equation}%
A worker who instead leaves after training keeps $T$ and is hired in period
2 at $m_{\theta }(\lambda )$. Full participation, with both workers staying,
is therefore an equilibrium if and only if%
\begin{equation}
U(\lambda ,0)\geq m_{\theta }(\lambda )\Longleftrightarrow x^{\ast }(\lambda
)\leq c^{-1}\left( \frac{v}{2}\right) \text{.}  \tag{PC}  \label{PC}
\end{equation}%
Condition (\ref{PC}) requires trained workers to anticipate low enough
effort to justify staying. Training affects participation only through
effort, since the expected market wage equals the outside offer and neither
party earns surplus from retention at $t=2$. Because effort peaks at $%
\lambda _{x}^{o}$, (\ref{PC}) holds at every mix under the following
assumption, which we also maintain throughout.

\begin{description}
\item[Assumption 4.] $c^{\prime }\left( c^{-1}\left( \dfrac{v}{2}\right)
\right) >\dfrac{1}{\pi }+\dfrac{v^{2}}{16\sigma _{\varepsilon }^{2}}$.
\end{description}

Assumption 4 says that the raise compensates for the effort the contest
elicits at any training mix.\footnote{%
Given Assumption 3, Assumption 4 holds whenever $v\geq 0.56\,\sigma
_{\varepsilon }$ ($v\geq 0.26\,\sigma _{\varepsilon }$ for quadratic cost),
and it is implied by Assumption 2 when $\sigma _{\eta }\leq 3.9\,\sigma
_{\varepsilon }$. When it fails, the firm satisfies (\ref{PC}) by increasing
core training, which lowers effort beyond $\lambda _{x}^{o}$; we omit this
case for brevity. See Name-Correa and Yildirim (\hyperlink{bib44}{2024}) for
an analysis of participation constraints in career-concerns tournaments.}
Then (\ref{PC}) holds strictly for every $\lambda $, so full participation
is the unique equilibrium of the participation stage (Lemma B1). Moreover,
since $U(\lambda ,0)>m_{\theta }(\lambda )\geq \theta _{0}$, the monopsonist
optimally makes no upfront transfer, $T^{o}=0$.

\subsection{The firm's training design}

\label{sec3_3}

Because the firm matches market offers at $t=2$, its expected profit per
worker is period-1 output net of the raise's cost, so its program is%
\begin{equation}
\left\{ \lambda ^{o}\right\} =\arg \max_{\lambda \in \lbrack 0,1]}\Pi
(\lambda )\equiv m_{\theta }(\lambda )+x^{\ast }(\lambda )-\frac{\kappa v}{2}%
\text{ \ s.t. \ (\ref{PC}).}  \tag{FP}  \label{FP}
\end{equation}%
By Assumption 4, (\ref{PC}) is slack at every mix. With $v$ exogenous, the
firm faces only the skill--incentive tradeoff: more core training raises
mean skill but, beyond $\lambda _{x}^{o}$, lowers effort. Expected output
need not be single-peaked, and (\ref{FP}) may admit multiple solutions,
collected in $\left\{ \lambda ^{o}\right\} $.

\begin{proposition}
\textbf{(optimal training mix)} An optimal training mix exists, and every
optimal mix lies on the downward-sloping side of effort, $\lambda
^{o}>\lambda _{x}^{o}$. Moreover, there exists $\overline{m}_{\mathcal{C}%
}>m_{\eta }$ such that%
\begin{equation*}
\left\{ \lambda ^{o}\right\} \left\{ 
\begin{tabular}{lll}
$\subset (\lambda _{x}^{o},1)$ & if & $m_{\eta }<m_{\mathcal{C}}<\overline{m}%
_{\mathcal{C}}$ \\ 
&  &  \\ 
$=\{1\}$ & if & $\overline{m}_{\mathcal{C}}<m_{\mathcal{C}}$.%
\end{tabular}%
\right.
\end{equation*}%
At $m_{\mathcal{C}}=\overline{m}_{\mathcal{C}}$, pure core training and an
interior mix are both optimal. If $c(x)=kx^{2}/2$, the optimal mix is unique
except at $m_{\mathcal{C}}=\overline{m}_{\mathcal{C}}$.
\end{proposition}

Because of the skill--incentive tradeoff, the firm places more weight on
core training than effort maximization alone would dictate, $\lambda
^{o}>\lambda _{x}^{o}$ (see Figure 1b). When the core skill gain is below $%
\overline{m}_{\mathcal{C}}$, the firm stops short of pure core training,
which creates ex post heterogeneity and boosts career incentives. In terms
of contest design, heterogeneity in unobserved skills acts as noise, which
typically lowers effort (Dechenaux et al. \hyperlink{bib16}{2015}; Chowdhury
et al. \hyperlink{bib15}{2023}); here the career prize is endogenous to that
heterogeneity, and leveling skills would eliminate it. Above $\overline{m}_{%
\mathcal{C}}$, the skill gain outweighs any incentive gain, and the firm
forgoes career concerns altogether.

\medskip \noindent \textit{Allocative promotions.} Promotion may also assign
the winner to a job in which skill is more productive (Waldman \hyperlink{bib48}%
{1984}). Our analysis is robust to a small such premium. Suppose the
promoted worker's skill returns $r\geq 1$ in a post only the incumbent has,
so that the firm keeps the rent $(r-1)\mathbb{E}[\theta _{i}|\text{win}]$;
wages, effort, and participation are unchanged. The rent gives selection a
value, since idiosyncratic training widens the expected skill gap between
the promoted worker and his peer. Proposition B1 shows that $\lambda
^{o}(r)>\lambda _{x}^{o}$ for all $r$ below some $\overline{r}>1$, and that
under quadratic cost a small premium lowers an interior optimal mix toward $%
\lambda _{x}^{o}$. The same selection motive returns in Section~\ref{sec4_2}%
, so the baseline abstracts from it.

\section{Certification and general training}

\label{sec4}

We now examine two classic issues in human capital theory: certification,
which makes the training mix observable to outside employers, and general
training, which makes skills transferable to them.

\subsection{Certification}

\label{sec4_1}

The baseline assumes the training mix $\lambda $ is publicly observable. In
practice, outside employers learn $\lambda $ only if the firm or a third
party certifies the program's content. Unlike competency exams such as the
CPA, which test what a worker knows, corporate credentials document the
program---its curricula, tracks, and mentorship---and so reveal whether
training was common across workers or tailored to each worker. We study
certification in this sense, as a costless commitment to a training mix: it
documents what workers are taught rather than whether they are trained.

Two questions follow. Will the firm self-certify its training content? And,
if not, is regulation needed? Consider first no certification. For clarity,
we present the analysis for a deterministic training mix here; the proof of
Proposition 2 rules out randomized mixes.\footnote{%
A randomizing firm would expose outside employers to a winner's curse,
driving each rank's offer down to that rank's lowest value to the firm
across the mixes in its support. Keeping both workers at these offers,
however, the firm would strictly prefer the highest such mix.} Workers
observe $\lambda $ through the training they receive, but the market does
not; it conjectures $\lambda ^{\ast }$ and sets career wages accordingly.
Eq.~(\ref{FOC_i}) then becomes%
\begin{equation}
p(\lambda )\left[ v+2q(\lambda ^{\ast })\right] =c^{\prime }(x^{\ast
}(\lambda ;\lambda ^{\ast }))\text{.}  \label{FOC_i_disclosure}
\end{equation}%
The marginal probability of winning $p$ depends on the actual mix, the
career premium $2q$ on the conjectured one. Although the market's conjecture 
$\lambda ^{\ast }$ fixes the career premium, the firm can still affect the
incentives to win through its actual mix, which determines how much skill
differences, rather than effort, decide the contest.

The firm's private knowledge of $\lambda $ also matters in retention. Given
the rank, the market values a worker at $m_{\theta }(\lambda ^{\ast })\pm
q(\lambda ^{\ast })$ and the firm at $m_{\theta }(\lambda )\pm q(\lambda )$.
Writing $\Delta m\equiv m_{\mathcal{C}}-m_{\eta }$, the firm's margin is $%
(\lambda -\lambda ^{\ast })\Delta m+q(\lambda )-q(\lambda ^{\ast })$ on the
promoted worker and $(\lambda -\lambda ^{\ast })\Delta m-(q(\lambda
)-q(\lambda ^{\ast }))$ on the nonpromoted worker, and it matches a worker's
offer only if its margin on him is nonnegative. Averaged over the two ranks,
its period-2 profit per worker is therefore%
\begin{equation}
R(\lambda ;\lambda ^{\ast })\equiv \frac{1}{2}\left[ (\lambda -\lambda
^{\ast })\Delta m+q(\lambda )-q(\lambda ^{\ast })\right] ^{+}+\frac{1}{2}%
\left[ (\lambda -\lambda ^{\ast })\Delta m-(q(\lambda )-q(\lambda ^{\ast }))%
\right] ^{+}\text{.}  \label{R_C}
\end{equation}%
In equilibrium, $R=0$: the firm earns no retention rent and retains both
workers. A no-certification equilibrium is a fixed point of the firm's
problem:%
\begin{equation}
\lambda ^{\ast }\in \arg \max_{\lambda \in \lbrack 0,1]}\left[ m_{\theta
}(\lambda )+x^{\ast }(\lambda ;\lambda ^{\ast })+R(\lambda ;\lambda ^{\ast })%
\right] \text{ \ \ s.t. \ \ }x^{\ast }(\lambda ;\lambda ^{\ast })\leq
c^{-1}\left( \frac{v}{2}\right) \text{.}  \tag{FP-C}  \label{FP-C}
\end{equation}%
The constraint has the form of (PC) because an early leaver, too, is paid at
the market's conjecture, $m_{\theta }(\lambda ^{\ast })$. By Assumption 4,
it holds at $\lambda =\lambda ^{\ast }$ for every conjecture $\lambda ^{\ast
}$, and along every deviation from $\lambda ^{\ast }=1$, since $x^{\ast
}(\lambda ;1)\leq x^{\ast }(1)$.

Pure core training is the only equilibrium candidate. Given any conjecture $%
\lambda ^{\ast }<1$, more core training than the market expects raises mean
skill, raises effort through $p(\lambda )$, and raises the retention rent,
since the market undervalues mean skill relative to the firm. The opposite
deviation, which we call \emph{cream-skimming}, is what can undo $\lambda
^{\ast }=1$. Expecting pure core training, the market offers every worker $%
m_{\theta }(1)$, since $q(1)=0$. A firm that trains more idiosyncratically
then retains its promoted worker, worth $m_{\theta }(\lambda )+q(\lambda )$,
at that wage and dismisses its nonpromoted worker, worth $m_{\theta
}(\lambda )-q(\lambda )$, to a market that overpays him. The option is worth 
$\frac{1}{2}[q(\lambda )-(1-\lambda )\Delta m]^{+}$; against it, the
deviation forgoes mean skill, $(1-\lambda )\Delta m$, and effort, $x^{\ast
}(1)-x^{\ast }(\lambda ;1)$, since winning becomes more a matter of skill
than of effort. Condition (\ref{cost_ceiling}) below makes the forgone
effort alone outweigh the option, even at a zero core skill premium; Remark
1 discusses the case where it fails.

To ask whether the firm certifies efficiently, we use a second-best
benchmark: a planner who could dictate the training mix but not effort%
\footnote{%
A planner who could also dictate effort would choose pure core training,
which maximizes mean skill, and effort at which $c^{\prime }(x)=1$. Since
effort is unobservable, no regulator can implement this benchmark.}
evaluates a certification regime by \textit{each} worker's expected
contribution to surplus over the two periods,%
\begin{equation}
S(\lambda )\equiv 2m_{\theta }(\lambda )+x^{\ast }(\lambda )-c(x^{\ast
}(\lambda ))-\frac{(\kappa -1)v}{2}\text{,}  \label{S_lambda}
\end{equation}%
where the last term, the raise's excess cost, is constant here given fixed $%
v $.

\begin{proposition}
In addition to Assumptions 1--4, suppose that%
\begin{equation}
c^{\prime \prime }(x)\leq \frac{2v\left[ p(1)-p(0)\right] }{q(0)}\text{ \ \
for all }x\geq 0\text{.}  \label{cost_ceiling}
\end{equation}%
Then, pure core training, $\lambda ^{\ast }=1$, is the unique
no-certification equilibrium, in pure or mixed strategies. Relative to this
equilibrium:
\end{proposition}

\begin{itemize}
\item[\textbf{(a)}] \textit{The firm prefers certification, and strictly so
if and only if }$m_{\mathcal{C}}<\overline{m}_{\mathcal{C}}$\textit{, i.e.,
when }$1\notin \{\lambda ^{o}\}$\textit{.}

\item[\textbf{(b)}] \textit{There exist social thresholds }$m_{\eta }<%
\underline{m}_{\mathcal{C}}^{S}<\overline{m}_{\mathcal{C}}^{S}<\overline{m}_{%
\mathcal{C}}$\textit{\ such that the planner strictly prefers certification
if }$m_{\mathcal{C}}<\underline{m}_{\mathcal{C}}^{S}$\textit{\ and no
certification if }$\overline{m}_{\mathcal{C}}^{S}\leq m_{\mathcal{C}}<%
\overline{m}_{\mathcal{C}}$\textit{.}
\end{itemize}

\begin{figure}[tbp]
\centering
\includegraphics[width=\textwidth]{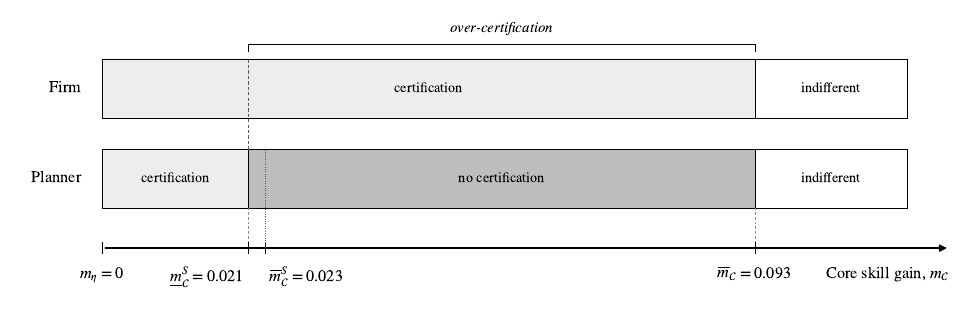}
\par
\medskip
\par
\textbf{Figure 2:} Over-Certification
\par
\smallskip
\par
{\small Note: Parameters as in Figure 1. Here, the planner also prefers no
certification between $\underline{m}_{\mathcal{C}}^{S}$ and $\overline{m}_{%
\mathcal{C}}^{S}$.}
\end{figure}

Without certification, the firm trains only for core skill and a level
contest. By Proposition 1, however, pure core training is generally
suboptimal for the firm, since it dilutes career incentives excessively. The
firm therefore always prefers certification to adjust the mix credibly,
strictly so unless the core skill premium is large enough to make pure core
training optimal (part (a)). A planner who internalizes effort costs and
values the skill workers carry into period 2 may instead strictly prefer no
certification, which induces pure core training and moderate effort;%
\footnote{%
The firm values only period-1 output, since workers' period-2 skill is bid
away in retention.} only when the core skill premium is small does she too
prefer certification (part (b); see Figure 2). For $m_{\mathcal{C}}>%
\overline{m}_{\mathcal{C}}$, the two regimes coincide.

Part (a) helps rationalize the growing use of corporate academies that issue
externally recognized credentials. Walmart, Amazon, and McDonald's have
partnered with colleges to award degree credit for their internal programs (%
\href{https://hrgrapevine.com/us/content/article/2024-09-04-walmart-mcdonalds-offer-college-credits-for-corporate-learning-should-your-company-do-the-same}%
{Broomfield 2024}). Credit-recommendation services review the program
itself---its length, assessments, and subject matter---as when the American
Council on Education issued credit recommendations for McDonald's training
curriculum (\href{https://mcdonalds.mediaroom.com/2005-11-22-McDonalds-U-S-Training-Curriculum-Awarded-46-College-Credit-Recommendations}%
{McDonald's 2005}); credit goes mainly to training that is \textquotedblleft
standardized, structured and measurable\textquotedblright\ (\href{https://www.npr.org/2024/07/08/nx-s1-4758144/walmart-mcdonalds-college-degree}%
{Selyukh 2024}). Where the mix is hard to verify, as when training is
informal and unscheduled, or where the firm lacks broad labor-market
recognition, certification conveys little; by part (b), its absence need not
call for regulation that mandates it.

Proposition 2 qualifies the prevailing view that firms avoid certifying
training to retain information rents (e.g., Katz and Ziderman \hyperlink{bib32}%
{1990}; Chang and Wang \hyperlink{bib14}{1996}; Acemo\u{g}lu and Pischke 
\hyperlink{bib2}{1998}, \hyperlink{bib5}{2000}). In that literature,
certification reveals what a worker has learned, and withholding it lets the
firm pay trained workers below their productivity. Here, absent
certification, the firm's only private information is the training mix,
which is common to both workers, so a correct market conjecture leaves it no
rent, only a temptation to cream-skim. Certification removes this temptation
and, in turn, the dilution of career incentives. Proposition 2 also
complements Heckman et al. (\hyperlink{bib29}{1994}): the inefficiency here
is not that firms shift training costs onto workers, but that certification
may lead them to underprovide core training to sharpen incentives.

\begin{remark}
\textbf{(unresponsive effort) }If $c^{\prime \prime }$ exceeds the bound in (%
\ref{cost_ceiling}), so that effort responds little to incentives, pure core
training remains the only candidate for a no-certification equilibrium. It
is an equilibrium if and only if the core skill premium is large enough, $m_{%
\mathcal{C}}\geq \underline{m}_{\mathcal{C}}\equiv m_{\eta }+\underline{%
\Delta }$, where $\underline{\Delta }\geq 0$ is defined in the proof of this
remark. For $m_{\mathcal{C}}<\underline{m}_{\mathcal{C}}$, a
no-certification equilibrium does not exist, in pure or mixed strategies:
against pure core training, the firm gains by cream-skimming, and
randomizing over training mixes does not pay, owing to the winner's curse.
Certification is needed for an equilibrium to exist. Parts (a) and (b) of
Proposition 2 still hold as comparisons between the certified equilibrium
and pure core training, although the latter no longer arises without
certification.
\end{remark}

\subsection{General training}

\label{sec4_2}

Becker (\hyperlink{bib11}{1964}) shows that in competitive labor markets
workers, not firms, pay for general training, since they capture its return.
Yet firms often appear to bear the cost. Later work offers several
explanations, notably frictions that compress wages (e.g., Acemo\u{g}lu 
\hyperlink{bib1}{1997}; Acemo\u{g}lu and Pischke \hyperlink{bib3}{1999a}, 
\hyperlink{bib4}{b}). We offer a different rationale: even absent wage
compression, firms may provide general training to motivate career-concerned
workers. With training resources given, the firm pays for general training
by forgoing the retention rent it would earn on firm-specific skills.

Let $\tau \equiv (\tau _{\mathcal{C}},\tau _{\eta })\in \lbrack \underline{%
\tau }_{\mathcal{C}},1]\times \lbrack \underline{\tau }_{\eta },1]$ denote
the transferable fractions of core and idiosyncratic skills. The lower
bounds $0\leq \underline{\tau }_{\mathcal{C}},\underline{\tau }_{\eta }<1$
capture transfers beyond the firm's control. Outside employers value only%
\begin{equation}
\theta _{i\tau }=\theta _{0}+\tau _{\mathcal{C}}\lambda \mathcal{C}+\tau
_{\eta }(1-\lambda )\eta _{i}\text{.}  \label{theta_i_tao}
\end{equation}%
Because output depends on the full skill set, the tournament still depends
on $\theta _{i}$, and (\ref{FOC_i}) becomes\footnote{%
See the proof of Proposition 3 for details.}%
\begin{equation}
p(\lambda )\left[ v+2\tau _{\eta }q(\lambda )\right] =c^{\prime }(x^{\ast
}(\lambda ;\tau _{\eta }))\text{.}  \label{FOC_i_tao}
\end{equation}%
Idiosyncratic skill transferability scales the career incentive by $\tau
_{\eta }$ and, as before, core skills play no incentive role. Since workers
receive market wages, participation (\ref{PC}) is modified to%
\begin{equation}
x^{\ast }(\lambda ;\tau _{\eta })\leq c^{-1}\left( \frac{v}{2}\right) \text{,%
}  \tag{PC-T}  \label{PC-T}
\end{equation}%
which holds at every mix by Assumption 4, since $x^{\ast }(\lambda ;\tau
_{\eta })\leq x^{\ast }(\lambda )$.

Retention now depends on rank, even in equilibrium. The firm values a worker
at $m_{\theta }(\lambda )\pm q(\lambda )$, the symmetric-information wage in
(\ref{w_i_n_2}), and the market at $\mathbb{E}[\theta _{i\tau }]\pm \tau
_{\eta }q(\lambda )$. The firm's margin is the difference, $\omega (\lambda
)\pm (1-\tau _{\eta })q(\lambda )$, where%
\begin{equation*}
\omega (\lambda )\equiv \lambda (1-\tau _{\mathcal{C}})m_{\mathcal{C}%
}+(1-\lambda )(1-\tau _{\eta })m_{\eta }\text{.}
\end{equation*}%
The margin on the promoted worker is nonnegative, so he is retained. The
nonpromoted worker is dismissed when the firm's margin on him is negative, %
\mbox{$\omega (\lambda )-(1-\tau _{\eta })q(\lambda )<0$}.\footnote{%
The market faces no winner's curse here: dismissal reflects the firm's lower
valuation of his skills, not private information about them.} The firm's
retention rent, averaged over the two ranks, is%
\begin{equation*}
R(\lambda ,\tau )\equiv \omega (\lambda )+\frac{1}{2}\left[ (1-\tau _{\eta
})q(\lambda )-\omega (\lambda )\right] ^{+}\text{,}
\end{equation*}%
and the firm solves%
\begin{equation}
\left\{ (\lambda _{\tau ^{o}}^{o},\tau ^{o})\right\} =\arg \max_{\lambda
,\tau }\left[ m_{\theta }(\lambda )+x^{\ast }(\lambda ;\tau _{\eta
})+R(\lambda ,\tau )\right] \text{ \ s.t. \ (\ref{PC-T}).}  \tag{FP-T}
\label{FP-T}
\end{equation}

As in Section~\ref{sec4_1}, the option not to match an outside offer is
worthless when the market values a worker as the firm does. Here,
firm-specific idiosyncratic skills give it value on the equilibrium path.
The firm keeps the upside of the promoted worker's firm-specific skill and
leaves the downside of the nonpromoted worker's to the market, an up-or-out
policy captured by the last term of $R$. Making idiosyncratic skills
transferable thus shifts the value of the promotion signal from the firm's
retention option to the workers' career incentives. Which use prevails
depends on how strongly effort responds to incentives: by (\ref{FOC_i_tao}),
a unit of transferability increases effort by $2p(\lambda )q(\lambda
)/c^{\prime \prime }$ and costs the firm up to $q(\lambda )/2$ in option
value, so the comparison is between $c^{\prime \prime }$ and $4p(\lambda )$,
which ranges from $4p(0)$ to $4p(1)$. In what follows, sets are compared in
the strong set order, $\geq _{S}$ (Milgrom and Shannon \hyperlink{bib41}{1994%
}).

\begin{proposition}
The firm keeps core skills firm-specific, $\tau _{\mathcal{C}}^{o}=%
\underline{\tau }_{\mathcal{C}}$. Moreover:
\end{proposition}

\begin{itemize}
\item[\textbf{(a)}] \textup{(general training)} \textit{If }$c^{\prime
\prime }(x)\leq 4p(0)$\textit{\ for all }$x\geq 0$\textit{\ and }$(2-%
\underline{\tau }_{\mathcal{C}})m_{\mathcal{C}}<\overline{m}_{\mathcal{C}%
}-m_{\eta }$\textit{, then for sufficiently small }$m_{\eta }$\textit{,
optimal training satisfies }$\lambda _{\tau ^{o}}^{o}<1$\textit{\ and }$\tau
_{\eta }^{o}=1$\textit{; both workers are retained.}

\item[\textbf{(b)}] \textup{(up-or-out)} \textit{If }$c^{\prime \prime
}(x)\geq 4p(1)$\textit{\ for all }$x\geq 0$\textit{, then for sufficiently
small }$m_{\mathcal{C}}$\textit{, optimal training satisfies }$\lambda
_{\tau ^{o}}^{o}<1$\textit{\ and }$\tau _{\eta }^{o}=\underline{\tau }_{\eta
}$\textit{; the promoted worker is retained and the nonpromoted worker is
dismissed.}

\item[\textbf{(c)}] \textup{(training mix)} \textit{In part (a), }$\{\lambda
_{\tau ^{o}}^{o}\}\geq _{S}\{\lambda ^{o}\}$\textit{. In part (b), if }$%
c(x)=kx^{2}/2$\textit{, }$\{\lambda _{\tau ^{o}}^{o}\}\leq _{S}\{\lambda
^{o}\}$\textit{.}
\end{itemize}

The firm keeps the training that mainly raises average skill firm-specific
and, when effort is responsive, makes the training that mainly boosts
incentives general (part (a)). Keeping core skills firm-specific lowers
retention pay at no incentive cost. Making idiosyncratic skills transferable
forgoes the option value and, for $m_{\eta }>0$, raises retention pay, but
the career premium it creates elicits effort worth more than the two
combined; the bound on $m_{\mathcal{C}}$ keeps some idiosyncratic training
in the mix. Once idiosyncratic skills are general, effort is as in the
baseline, and the firm's only gain from the market's partial valuation is
the part of core skill it does not pay for, $\lambda (1-\underline{\tau }_{%
\mathcal{C}})m_{\mathcal{C}}$. This gain grows with core training, and the
firm therefore standardizes more of the program than in the baseline (part
(c)).

When effort responds little to incentives, the firm forgoes the career
premium and uses firm-specificity to select (part (b)). It keeps
idiosyncratic skills in-house, retains the promoted worker, and dismisses
the nonpromoted one, whom outside employers, unaffected by his poor fit with
the firm, value more. The option derives from the firm-specific part of the
reputational gain, $(1-\tau _{\eta })q(\lambda )$, which decreases with core
training, and the firm therefore shifts the mix toward idiosyncratic
training (part (c)). Part (c) assumes quadratic cost here, under which the
effort forgone is proportional to the career incentive. Firm-specific core
skills work against up-or-out: they make every worker worth more to the firm
than to the market, a margin that grows with the core share while the option
shrinks. Up-or-out therefore goes with a small core skill gain (part (b)).

Part (c) links the transferability of training to the design of its mix.
Firms that make individualized training transferable, through tuition
programs or external credentials, would standardize their in-house
curriculum more and retain nonpromoted workers. Firms that keep
individualized training in-house would rely on it more heavily and practice
up-or-out.

The retailers of the introduction fit part (a): their academies teach
company operations in-house, while their tuition programs pay for outside
degrees with no obligation to stay. Airline pilot training shows the same
structure within a single program. New hires begin with basic indoctrination
in the carrier's own operations manual and procedures (\href{https://www.ecfr.gov/current/title-14/chapter-I/subchapter-G/part-121/subpart-N/section-121.415}%
{14 CFR \S 121.415}), of no use to other employers. The airline also funds
the FAA type rating for the aircraft each pilot is assigned to, which
differs across a cohort spread over several fleets and which the pilot
carries to any later employer.

Part (b) also offers a new rationale for up-or-out contracts. Earlier work
explains them as a commitment against holdup of workers' firm-specific
investments (Kahn and Huberman \hyperlink{bib31}{1988}), as a signal of
ability from better-informed incumbents (Waldman \hyperlink{bib48a}{1990}),
and as on-the-job screening under limited junior positions (O'Flaherty and
Siow \hyperlink{bib44o}{1995}). Here, the firm and the market observe the
same ranking, and no position needs to be freed to test a new candidate.
Dismissal is not a commitment either: the firm releases the nonpromoted
worker because the market values him more. Nor does up-or-out motivate
workers: the firm adopts it when effort responds weakly to incentives,
giving up career incentives for a retention rent on the promoted worker.
Corporate law firms, where up-or-out is the traditional career model (Gilson
and Mnookin \hyperlink{bib27a}{1989}), fit this description. An associate
passed over for partnership typically moves to a corporate or government
position, which pays for his general legal skill regardless of how well his
specialization suited the firm. Section~\ref{sec5} asks how competition for
workers changes the firm's choices.

\section{Competing training firms and endogenous contracts}

\label{sec5}

When workers are scarce, training firms compete for them, bid away their
profit through an upfront transfer, and act like the constrained planner of
Section~\ref{sec4_1}, now choosing the raise as well. We show that relative
to monopsony, competition leads to a higher raise and more core training,
eliminates over-certification, and makes core skills transferable.

We extend the baseline as follows. There are $2M$ ex ante identical workers
and $N$ identical firms, $M,N\geq 1$, each firm with a two-position vacancy
to fill before training; the baseline is $M=N=1$. With $N<M$, workers are in
excess supply and, under limited liability, cannot bid for positions. Each
firm then fills its vacancy, and the game reduces to $N$ replicas of the
baseline. With $N>M$, some firms are left without workers and can undercut
any posted contract, which makes competition Bertrand in contracts. We
ignore the knife-edge case $N=M\geq 2$. Only the contracting stage of the
baseline changes: each firm now posts its entire contract, an upfront
transfer, the training mix, and the raise.

\begin{itemize}
\item $t=0$ \textbf{(Contracting \& Cohort Formation):} Firms simultaneously
post $(T_{j},\lambda _{j},v_{j})\in \mathbb{R}_{+}\times \lbrack 0,1]\times 
\mathcal{V}$, where the pay band $\mathcal{V}$ is a compact subinterval of
the range in Assumption 2 on which Assumption 4 holds. Workers independently
choose among the posted contracts. Applicants are assigned by a fixed,
nonstrategic rule, at most one pair per firm. Workers assigned to a filled
vacancy receive $T_{j}$; an unmatched worker takes the market job at $\theta
_{0}$.\footnote{%
Rosters close at $t=0$: a lone recruit cannot join a rival's contest. This
matters only off path, since all active firms offer the same utility (Lemma
4).}
\end{itemize}

The remaining stages are as in Section~\ref{sec2}, with firm $j$'s training
mix $\lambda _{j}$ and raise $v_{j}$. Let $x^{\ast }(\lambda ,v)$ denote
equilibrium effort, which is unique by Lemma 1. $U$ in (\ref{U_def}), $\Pi $
in (\ref{FP}), and $S$ in (\ref{S_lambda}) now also take $v$ as an argument.
Match surplus is profit plus workers' utility, $S=\Pi +U(\lambda ,v,0)$,
with $T$ a transfer between them. Because $T$ is sunk at $t=1\mathrm{a}$,
post-training participation is again (\ref{PC}), evaluated at $x^{\ast
}(\lambda ,v)$, and holds on $\mathcal{Q}\equiv \lbrack 0,1]\times \mathcal{V%
}$ by Assumption 4. As in Section~\ref{sec2}, we take $\theta _{0}$ large
enough that $\Pi >0$ on $\mathcal{Q}$, implying $S>\theta _{0}$ as well.

Throughout, we require worker choices to be immune to joint deviations by
pairs: two unmatched workers can fill a vacancy together, and a firm posting
a better contract attracts a pair.

When vacancies are scarce, endogenizing the contract preserves the
baseline's training-mix results, since $T$ is sunk and $\kappa v/2$ does not
depend on $\lambda $. We record the result for comparison.

\begin{lemma}
Let $N<M$. Then $T^{o}=0$, and each firm's program is 
\begin{equation}
\max_{(\lambda ,v)\in \mathcal{Q}}\Pi (\lambda ,v)\text{.}  \tag{FP-M}
\label{FP-M}
\end{equation}%
A solution $(\lambda ^{o},v^{o})$ exists.
\end{lemma}

Next, suppose workers are scarce ($N>M$). A firm's training program is built
around the promotion contest and runs only with a worker pair.\footnote{%
This is without loss. If firms could also post terms for a lone recruit,
none would be trained in equilibrium: a lone recruit exerts no effort and,
since effort is undersupplied, generates less surplus than a paired worker,
so a firm gains by offering pair terms that leave both workers better off.
See Lemma B2.} A worker who applies to a vacancy alone is unmatched and
takes the market job at $\theta _{0}$. A contract is therefore worth its
promised utility to a worker only if a second worker also applies. The
workers' choice among posted contracts thus becomes a coordination game: two
workers may stay with an inferior contract because neither gains by
switching alone. Immunity to pair deviations rules out such coordination
failures. An equilibrium consists of posted contracts, worker choices immune
to pair deviations, and assignments under the fixed matching rule, such that
no firm has a profitable deviation; continuation play follows Section~\ref%
{sec3}. An equilibrium is \emph{with trade} if some cohort is trained, and a
firm is \emph{active} if it fills its two positions.

\begin{lemma}
Let $N>M$. An equilibrium with trade exists. In every such equilibrium, each
active firm earns zero profit, leaves each worker the match surplus $\max_{%
\mathcal{Q}}S$, and posts a contract whose $(\lambda ,v)$ solves 
\begin{equation*}
\max_{(\lambda ,v)\in \mathcal{Q}}S(\lambda ,v)\text{.}
\end{equation*}
\end{lemma}

Competition simply replaces profit with match surplus as the firm's
objective.\footnote{%
Lazear and Rosen (\hyperlink{bib37}{1981}, pp.~844--46) show that
competition for workers sets the prize spread to maximize their expected
utility net of investment costs; here, with career concerns, it also sets
the training mix.} Workers capture this surplus, which is more than they
receive under monopsony. In effect, a competing firm offers the training mix
and raise that workers themselves would commit to before the contest,
despite the effort it demands. Such a firm values effort net of its cost, at 
$1-c^{\prime }(x^{\ast })$ per unit, whereas a monopsonist values it at its
full output.\footnote{%
Without limited liability, a monopsonist would reach the same $(\lambda ,v)$
as competing firms: it would extract workers' surplus through an upfront fee
and maximize $S$ as well. Workers' inability to pay for training upfront,
long seen as a reason firms sponsor it, here also shapes the training mix.}

To compare monopsony and competition, for each $\lambda $ let $\mathcal{V}%
^{o}(\lambda )$ and $\mathcal{V}^{c}(\lambda )$ be the sets of raises in $%
\mathcal{V}$ maximizing $\Pi (\lambda ,\cdot )$ and $S(\lambda ,\cdot )$,
respectively. Likewise, for each $v\in \mathcal{V}$, let $\Lambda ^{o}(v)$
and $\Lambda ^{c}(v)$ be the sets of training mixes maximizing $\Pi (\cdot
,v)$ and $S(\cdot ,v)$. All four sets are compact.

\begin{proposition}
Let $N>M$. Then:\label{prop_competing}
\end{proposition}

\begin{itemize}
\item[\textbf{(a)}] \textup{(raise at a common mix)} \textit{At any training
mix, every competitive raise is at least as high as every monopsony raise: }$%
\min \mathcal{V}^{c}(\lambda )\geq \max \mathcal{V}^{o}(\lambda )$\textit{.}

\item[\textbf{(b)}] \textup{(mix at a common raise)} \textit{At any raise,
every competitive mix has at least as much core training as every monopsony
mix: }$\min \Lambda ^{c}(v)\geq \max \Lambda ^{o}(v)$\textit{.}

\item[\textbf{(c)}] \textup{(joint comparison)} \textit{If, in addition, }$%
c^{\prime \prime \prime }\geq 0$\textit{, competition induces a higher raise
and more core training: }$\{(\lambda ^{c},v^{c})\}\geq _{S}\{(\lambda
^{o},v^{o})\}$\textit{.}
\end{itemize}

A higher raise benefits workers: each expects half of it, which exceeds the
extra effort cost it induces. Competing firms pass this gain on and
therefore offer a higher raise than a monopsonist (part (a)). Because they
internalize workers' effort cost and period-2 skill, they value effort less
and skill more than a monopsonist, which on the downward-sloping part of
effort means more core training (part (b)). More core training complements
the raise in the prize incentive $p(\lambda )v$, so the two choices move
together (part (c)). Competition need not eliminate idiosyncratic training,
however. Since effort is undersupplied, it remains valuable to a competing
firm.

Competition also affects certification and skill transferability. Recall
that certification lets a firm commit to idiosyncratic training, which
boosts career incentives. Competing firms, which maximize match surplus,
certify only when a planner would. Transferability strengthens the same
incentives. The higher outside wages it brings are a retention cost for a
monopsonist but a pure transfer within the match, so competing firms have no
reason to keep core skills firm-specific. For idiosyncratic skills, the
tradeoff of Proposition 3 remains: making them transferable raises effort,
while keeping them firm-specific allows an up-or-out policy. Because
competing firms value effort less than a monopsonist, transferability
requires effort to be more responsive. The next two remarks, proved in
Appendix A, make this precise.

\begin{remark}
\textbf{(certification under competition)} Suppose, as in Section~\ref%
{sec4_1}, firms post $(T_{j},v_{j})$ and choose $\lambda _{j}$ privately.
(a) At any posted raise, pure core training is the only candidate for a
no-certification equilibrium, and it is the unique equilibrium under (\ref%
{cost_ceiling}). (b) Competing firms certify if and only if some mix with $%
\lambda <1$ yields more surplus than pure core training; a monopsonist
facing the same raise then certifies too. Over-certification, as in
Proposition 2(b), thus requires monopsony power.
\end{remark}

\begin{remark}
\textbf{(transferability under competition)} Suppose firms choose skill
transferability as in Section~\ref{sec4_2}. For competing firms, full core
transferability is always optimal, and strictly so under an up-or-out policy
with $\lambda >0$, where the dismissed worker produces more elsewhere. The
preference for firm-specific core skills in Proposition 3 thus requires
monopsony power. For idiosyncratic skills, the choice mirrors Proposition 3.
If $c^{\prime \prime }(x)\leq 4(1-\gamma )p(0)$ for all $x\geq 0$, where $%
\gamma \equiv \max_{\mathcal{Q}}c^{\prime }(x^{\ast }(\lambda ,v))<1$,
competing firms make them fully transferable and retain both workers. If $%
c^{\prime \prime }(x)\geq 4(1-\underline{\gamma })p(1)$ for all $x\geq 0$,
where $\underline{\gamma }\equiv p(0)\min \mathcal{V}$, and $m_{\mathcal{C}}$
is sufficiently small, they keep them firm-specific and adopt an up-or-out
policy. Both cost bounds lie below their counterparts in Proposition 3.
\end{remark}

Competition thus removes the wage motive for firm-specific skills but not
the up-or-out policy. Competing firms adopt it to place the nonpromoted
worker where he is more productive, not to hold down pay.

\section{Asymmetric performance information}

\label{sec6}

So far, the firm and the market have been equally informed about
performance. Relaxing this assumption, we show that when the firm privately
observes performance, training becomes more idiosyncratic, regardless of
market structure. Such private information is a classic friction behind
firm-sponsored training (e.g., Acemo\u{g}lu and Pischke \hyperlink{bib2}{1998%
}). Idiosyncratic training makes performance more informative about relative
skill, which raises both the firm's information rent and the career premium.
The first effect drives our result when vacancies are scarce, the second
when workers are.

To isolate the role of asymmetric information, we modify the Section~\ref%
{sec5} setting in three ways. First, the raise $v$ is fixed, so firms post
only $(T_{j},\lambda _{j})$. Second, core training is perfectly predictable, 
$\sigma _{\mathcal{C}}=0$, so that the firm's private information concerns
relative skill only. Third, at $t=2$ the firm privately observes outputs $%
\mathbf{y}$, though it still cannot contract on them, while the market
continues to observe only the promotion outcome.

With these modifications alone, the market would face a winner's curse
against the better-informed incumbent and would unravel. In practice,
workers also change employers for reasons unrelated to performance. As in
Greenwald (\hyperlink{bib28g}{1986}), we capture this with a separation
shock $s_{i}\in \{0,1\}$, drawn independently across workers and of outputs,
with $\Pr \{s_{i}=1\}=\rho \in (0,1)$. The firm and the worker observe $%
s_{i} $; the market does not. A separated worker cannot be retained at any
wage and takes his full skill to an outside employer. Period 2 then unfolds
as follows:\medskip

\begin{itemize}
\item $t=2\mathrm{a}$ \textbf{(Mobility):} Each worker draws $s_{i}$. The
firm observes $\mathbf{y}$ and $s_{i}$; the market observes the promotion
outcome.

\item $t=2\mathrm{b}$ \textbf{(Retention):} The market posts rank-contingent
offers $w_{H}$ and $w_{L}$, which the firm may match for workers with $%
s_{i}=0$. A separated or unmatched worker is paid the market's offer for his
rank. Period-2 output is realized, with effort zero.
\end{itemize}

Given outputs $\mathbf{y}$ and conjectured effort $x^{\ast }$, normal
updating gives the firm's posterior mean of worker $i$'s skill as%
\begin{equation*}
m_{\theta }(\lambda )+\delta (\lambda )Z_{i}\text{,}
\end{equation*}%
where the $Z_{i}$ are independent standard normals and $\delta (\lambda
)\equiv \sqrt{\pi }\,q(\lambda )$. With $\sigma _{\mathcal{C}}=0$ and equal
conjectured efforts, the ranking of outputs is the ranking of posterior
beliefs about skill. The firm therefore values the promoted worker at $%
m_{\theta }+\delta H$ and the nonpromoted worker at $m_{\theta }+\delta L$,
where $H\equiv \max \{Z_{1},Z_{2}\}$ and $L\equiv \min \{Z_{1},Z_{2}\}$,
with means $\pm 1/\sqrt{\pi }$.

Consider a worker of rank $R\in \{H,L\}$. In the baseline, where the firm
also observes only the ranking, the market's offer is $m_{\theta }+\delta \,%
\mathbb{E}[R]$ by (\ref{w_i_n_2}). Here, it is $w_{R}=m_{\theta }+\delta \,(%
\mathbb{E}[R]-d_{R})$, where $d_{R}$ measures the market's wage adjustment.
The market acquires the worker if he is separated or if the incumbent values
him below the offer, $R<\mathbb{E}[R]-d_{R}$. It earns $\delta d_{R}$ on
separated workers, who are drawn at random, and loses $\delta \,\mathbb{E}[(%
\mathbb{E}[R]-d_{R}-R)^{+}]$ on those the incumbent rejects. Zero expected
profit therefore requires%
\begin{equation}
\rho \,d_{R}=(1-\rho )\,\mathbb{E}\left[ \left( \mathbb{E}[R]-d_{R}-R\right)
^{+}\right] \text{.}  \label{ZP}
\end{equation}

\begin{lemma}
Let $d_{R}^{\ast }(\rho )$ solve (\ref{ZP}) for $R\in \{H,L\}$.
\end{lemma}

\begin{itemize}
\item[\textbf{(a)}] \textup{(wage discounts)} $d_{R}^{\ast }(\rho )$\textit{%
\ is unique, positive, and strictly decreasing in }$\rho $\textit{, and it
vanishes as }$\rho \rightarrow 1$\textit{; moreover, }$d_{L}^{\ast }(\rho
)>d_{H}^{\ast }(\rho )$\textit{.}

\item[\textbf{(b)}] \textup{(information rent)} \textit{Relative to the
baseline, a worker of rank }$R$\textit{\ takes a wage reduction of }$\delta
(\lambda )d_{R}^{\ast }(\rho )$\textit{, which is the firm's rent.}

\item[\textbf{(c)}] \textup{(career incentives)} \textit{The career premium }%
$w_{H}-w_{L}$\textit{\ is }$\chi (\rho )>1$\textit{\ times its baseline
value }$w^{+}-w^{-}$\textit{, where}%
\begin{equation}
\chi (\rho )\equiv 1+\frac{\sqrt{\pi }}{2}\left[ d_{L}^{\ast }(\rho
)-d_{H}^{\ast }(\rho )\right] \text{.}  \label{chi_def}
\end{equation}
\end{itemize}

The market discounts the nonpromoted worker's offer by more: the incumbent
rejects workers in the lower tail of each rank's distribution, and the
nonpromoted worker's valuation, the lower of two draws, has the longer lower
tail. Both the rent in (b) and the amplified premium in (c) scale with $%
\delta (\lambda )$, which strictly decreases in $\lambda $ and is zero under
pure core training.

Lemma 5 holds under either market structure. When vacancies are scarce, the
firm keeps the rent; under competition, the rent is bid away ex ante through
the upfront transfer. Market structure thus matters for training design but
not for participation, since the transfer is sunk when workers decide
whether to stay after training.

Relative to the baseline, however, participation tightens in either case. A
worker who stays expects to lose the average wage reduction, while one who
exits before the tournament still earns $m_{\theta }(\lambda )$, so (\ref{PC}%
) becomes%
\begin{equation}
c(x^{\ast })\leq \frac{v}{2}-\delta (\lambda )\frac{d_{H}^{\ast }(\rho
)+d_{L}^{\ast }(\rho )}{2}\text{.}  \tag{PC-A}  \label{PC-A}
\end{equation}%
By Assumption 4 and Lemma 5(a), (\ref{PC-A}) holds for $\rho $ close to $1$,
where the rent vanishes, but it can fail for smaller $\rho $: a worker who
expects a large wage discount may not stay for the tournament. Core training
lowers the rent, and pure core training always satisfies (\ref{PC-A}), since 
$\delta (1)=0$.

\begin{proposition}
Suppose $c(x)=kx^{2}/2$, participation (\ref{PC-A}) is slack at every mix,
and $\rho \geq 0.07$.\footnote{%
The bound on $\rho $ is needed only when workers are scarce, where it keeps
effort undersupplied. It is sufficient, not necessary; see the proof. At $%
\rho =0.07$, $\chi \approx 1.04$.} Then, under either market structure,
training is weakly more idiosyncratic with asymmetric information than in
the baseline.
\end{proposition}

Both effects of asymmetric information raise the return to idiosyncratic
training. When vacancies are scarce, the information rent drives the shift;
when workers are, the shift rests on amplified career incentives alone.
Competing firms value the extra effort net of its cost, and the bound on $%
\rho $ keeps effort undersupplied, so the amplified career premium increases
match surplus. Quadratic cost serves the career channel: with effort linear
in incentives, the extra effort from the amplified premium is proportional
to the career term $2p(\lambda )q(\lambda )$, which declines with core
training. The comparison then follows from increasing differences.\footnote{%
To first order, the amplified premium adds effort $(\chi -1)\cdot 2p(\lambda
)q(\lambda )/c^{\prime \prime }(x^{\ast })$. Under quadratic cost, this
falls with core training, as $2p(\lambda )q(\lambda )$ does. With $c^{\prime
\prime \prime }>0$, $c^{\prime \prime }(x^{\ast })$ is larger where effort
is higher, as under more idiosyncratic training, and the net effect of the
mix is ambiguous.} The rent channel needs no such restriction, since the
average rent $\delta (\lambda )[d_{H}^{\ast }+d_{L}^{\ast }]/2$ declines
with core training under any convex cost.

When (\ref{PC-A}) binds, the rent $\delta (\lambda )[d_{H}^{\ast
}+d_{L}^{\ast }]/2$, which is the wage reduction workers expect, equals
their entire surplus from the tournament, $v/2-c(x^{\ast })$. Private
information then does what limited liability rules out in Section~\ref{sec5}%
: it lets a monopsonist collect workers' surplus, through lower wages
instead of an upfront fee. In the example of Figure 1, (\ref{PC-A}) binds
for such a firm when $\rho $ is below $0.33$, in which case the firm chooses
the most idiosyncratic mix at which workers stay. Training remains more
idiosyncratic than in the baseline unless $\rho $ falls below $0.006$; for
smaller $\rho $, keeping workers takes more core training than the baseline
mix (as $\rho $ vanishes, the market's wage adjustments grow so severe that
the mix converges to pure core training). When workers are scarce, the rent
is returned upfront, and a binding (\ref{PC-A}) only favors more core
training.

\section{Conclusion}

\label{sec7}

Training determines not only how much workers know but also how much they
differ in skill, and hence what a promotion reveals to outside employers. By
choosing their training mix---curricula, tracks, and mentorship---firms
manage both skills and signals.

Our analysis highlights the distinct roles of career concerns and employer
monopsony power. Career concerns alone can explain voluntary certification
and firm-sponsored general training, even when the firm has no private
information about performance. Monopsony, however, can lead firms to
over-certify and to limit the transferability of core skills. Competition
eliminates these distortions and gives up-or-out contracts an allocative
rather than a rent-extraction rationale.

We close with two extensions. First, workers may differ in initial skill. By
reducing heterogeneity in acquired skills, core training can reinforce the
initial advantage, discouraging effort by both workers. Firms may then favor
idiosyncratic training, giving the underdog a chance to win and keeping the
favorite motivated.

Second, workers may be risk averse. Because idiosyncratic training widens
the wage gap between promoted and nonpromoted workers, the training mix
would also involve an incentive--insurance tradeoff, favoring core training,
which compresses wages.

\newpage

\section*{Appendix A: Proofs}

\setcounter{equation}{0}\renewcommand{\theequation}{A-\arabic{equation}}

\begin{proof}[Proof of Lemma 1]
Let $s\equiv \sqrt{2h(\lambda )+2\sigma _{\varepsilon }^{2}}$. By (\ref%
{theta_i}) and (\ref{Output_i}), $y_{i}-y_{-i}\sim \mathcal{N}%
(x_{i}-x_{-i},s^{2})$ and $\mathrm{Cov}(\theta _{i},y_{i}-y_{-i})=h(\lambda
) $. Since $\theta _{i}$ and $y_{i}-y_{-i}$ are jointly normal, we find%
\begin{equation}
\mathbb{E}[\theta _{i}|y_{i}-y_{-i}\gtrless 0]=m_{\theta }(\lambda )\pm 
\frac{h(\lambda )}{s}\frac{\phi (\alpha )}{1-\Phi (\pm \alpha )}\text{,}
\label{Ex_post_wage_win}
\end{equation}%
where%
\begin{equation}
\alpha =\overline{\alpha }(x_{i},x_{-i})\equiv -\frac{x_{i}-x_{-i}}{s}\text{.%
}  \label{Alpha}
\end{equation}%
Worker $i$'s payoff is (\ref{u_i_max}). The market evaluates wages at the
conjectured $\alpha ^{\ast }=\overline{\alpha }(x_{i}^{\ast },x_{-i}^{\ast
}) $, which a deviation does not change, while $i$'s winning probability is $%
1-\Phi (\overline{\alpha }(x_{i},x_{-i}^{\ast }))$. The first-order
condition, necessary since $c^{\prime }(0)=0$ and the marginal benefit of
effort is positive, is%
\begin{equation}
\frac{\phi (\alpha ^{\ast })}{s}\left( v+\frac{h(\lambda )}{s}\frac{\phi
(\alpha ^{\ast })}{\left[ 1-\Phi (\alpha ^{\ast })\right] \Phi (\alpha
^{\ast })}\right) =c^{\prime }(x_{i}^{\ast })\text{.}  \label{FOC_i_2}
\end{equation}%
Its left side is the same for both workers, since their $\alpha ^{\ast }$
differ only in sign and $\phi $ and $(1-\Phi )\Phi $ are symmetric. With $%
c^{\prime \prime }>0$, any pure-strategy equilibrium is thus symmetric, $%
x_{1}^{\ast }=x_{2}^{\ast }=x^{\ast }$, and $\alpha ^{\ast }=0$. Using $\phi
(0)=1/\sqrt{2\pi }$ and $\Phi (0)=\frac{1}{2}$, (\ref{FOC_i_2}) becomes $%
F(h(\lambda ))=c^{\prime }(x^{\ast })$, where%
\begin{equation}
F(h)\equiv \frac{v}{2\sqrt{\pi }\sqrt{h+\sigma _{\varepsilon }^{2}}}+\frac{h%
}{\pi (h+\sigma _{\varepsilon }^{2})}\text{, \ \ }h\geq 0\text{.}
\label{F_h}
\end{equation}%
By Assumption 1 and $F>0$, this has a unique solution, $x^{\ast }(\lambda
)=\psi \left( F(h(\lambda ))\right) $, with $\psi \equiv c^{\prime -1}$.

It remains to show that $x^{\ast }$ is a best reply. Holding $x_{-i}=x^{\ast
}$ and $\alpha ^{\ast }=0$, for every $x_{i}\geq 0$,%
\begin{equation}
\frac{\partial ^{2}u_{i}}{\partial x_{i}^{2}}=-\frac{\phi ^{\prime }(%
\overline{\alpha })}{s^{2}}\left( v+\frac{4\phi (0)h(\lambda )}{s}\right)
-c^{\prime \prime }(x_{i})\text{.}  \tag{SOC}  \label{SOC}
\end{equation}%
Since $\max_{\alpha }[-\phi ^{\prime }(\alpha )]=1/\sqrt{2\pi e}$, $%
s^{2}\geq 2\sigma _{\varepsilon }^{2}$, and $h/(h+\sigma _{\varepsilon
}^{2})^{3/2}<1/\sigma _{\varepsilon }$, the first term is less than $\frac{1%
}{\sqrt{2e}\,\sigma _{\varepsilon }}\left( \frac{v}{2\sqrt{\pi }\,\sigma
_{\varepsilon }}+\frac{1}{\pi }\right) $. Under the condition of the lemma,
each worker's payoff is therefore strictly concave in his own effort at
every $\lambda $, and $x^{\ast }$ is his best reply.
\end{proof}

\begin{proof}[Proof of Lemma 2]
By (\ref{F_h}),%
\begin{equation*}
F^{\prime }(h)=\frac{v}{4\sqrt{\pi }(h+\sigma _{\varepsilon }^{2})^{2}}%
\left( \frac{4\sigma _{\varepsilon }^{2}}{\sqrt{\pi }v}-\sqrt{h+\sigma
_{\varepsilon }^{2}}\right) \text{.}
\end{equation*}%
The term in parentheses is strictly decreasing in $h$, so $F$ is
single-peaked on $\mathbb{R}_{+}$, with peak $h^{c}=16\sigma _{\varepsilon
}^{4}/(\pi v^{2})-\sigma _{\varepsilon }^{2}$ if this is positive and $%
h^{c}=0$ otherwise. Because $\psi =c^{\prime -1}$ is strictly increasing and 
$h(\lambda )=(1-\lambda )^{2}\sigma _{\eta }^{2}$ is strictly decreasing on $%
[0,1]$, $x^{\ast }(\lambda )=\psi (F(h(\lambda )))$ is single-peaked in $%
\lambda $, with maximizer $\lambda _{x}^{o}=1-\sqrt{h^{c}}/\sigma _{\eta }$
when $h^{c}\in (0,\sigma _{\eta }^{2})$. $F$ does not depend on $m_{\mathcal{%
C}}$ or $m_{\eta }$, so neither do $x^{\ast }$ and $\lambda _{x}^{o}$.

Under Assumption 2, the upper bound on $v$ gives $h^{c}>0$, and the lower
bound gives $h^{c}<\sigma _{\eta }^{2}=h(0)$, so $\lambda _{x}^{o}\in (0,1)$%
. Effort is then undersupplied at every mix, $c^{\prime }(x^{\ast })<1$; it
suffices to check the peak:%
\begin{equation*}
c^{\prime }(x^{\ast }(\lambda _{x}^{o}))=F(h^{c})=\frac{1}{\pi }+\frac{v^{2}%
}{16\sigma _{\varepsilon }^{2}}<\frac{1}{\pi }+\frac{1}{\pi }<1\text{,}
\end{equation*}%
using $v<4\sigma _{\varepsilon }/\sqrt{\pi }$.
\end{proof}

\bigskip

\begin{proof}[Proof of Proposition 1]
Write $\Delta m\equiv m_{\mathcal{C}}-m_{\eta }$, and let%
\begin{equation}
g(\lambda )\equiv m_{\theta }(\lambda )+x^{\ast }(\lambda )
\label{Proof_Prop_1_1}
\end{equation}%
be the expected output per worker. Since $\Pi =g-\kappa v/2$ and (\ref{PC})
is slack, $\lambda ^{o}\in \arg \max_{\lambda \in \lbrack 0,1]}g(\lambda )$,
and an optimum exists because $g$ is continuous. Moreover, $g^{\prime
}(\lambda )=\Delta m+x^{\ast \prime }(\lambda )$, with $x^{\ast \prime }>0$
below $\lambda _{x}^{o}$ and $x^{\ast \prime }(\lambda _{x}^{o})=0$ ($%
\lambda _{x}^{o}\in (0,1)$ by Assumption 2), so $g^{\prime }>0$ on $%
[0,\lambda _{x}^{o}]$. Hence $\lambda ^{o}>\lambda _{x}^{o}$.

Define%
\begin{equation}
\overline{m}_{\mathcal{C}}\equiv m_{\eta }+\overline{\Delta }\text{, \ \ }%
\overline{\Delta }\equiv \max_{\lambda \in \lbrack 0,1]}\frac{x^{\ast
}(\lambda )-x^{\ast }(1)}{1-\lambda }\text{,}  \label{m_C_upper}
\end{equation}%
with the quotient extended to $\lambda =1$ by its limit, $-x^{\ast \prime
}(1)=0$. The maximum exists because $x^{\ast }$ is continuously
differentiable; it is positive because $x^{\ast }(\lambda _{x}^{o})>x^{\ast
}(1)$, and it does not depend on $m_{\mathcal{C}}$ or $m_{\eta }$. Since $%
g(1)-g(\lambda )=(1-\lambda )\Delta m-[x^{\ast }(\lambda )-x^{\ast }(1)]$:
if $m_{\mathcal{C}}>\overline{m}_{\mathcal{C}}$, then $g(1)>g(\lambda )$ for
all $\lambda <1$, and $\lambda ^{o}=1$; at $m_{\mathcal{C}}=\overline{m}_{%
\mathcal{C}}$, $1\in \{\lambda ^{o}\}$; and if $m_{\mathcal{C}}<\overline{m}%
_{\mathcal{C}}$, the maximizer $\widehat{\lambda }<1$ of the quotient gives $%
g(\widehat{\lambda })>g(1)$, so every $\lambda ^{o}\in (\lambda _{x}^{o},1)$.

\textit{Uniqueness under quadratic cost.} Let $c(x)=kx^{2}/2$ and $m_{%
\mathcal{C}}<\overline{m}_{\mathcal{C}}$. Then $x^{\ast }=F(h)/k$. Writing $%
\varsigma \equiv \sigma _{\varepsilon }^{2}$ and $u\equiv \sqrt{h+\varsigma }
$,%
\begin{equation*}
x^{\ast \prime \prime }(\lambda )=\frac{2\sigma _{\eta }^{2}}{k}\left[
F^{\prime }(h)+2hF^{\prime \prime }(h)\right] =\frac{2\sigma _{\eta }^{2}}{%
ku^{6}}Q(u)\text{, \ \ }Q(u)\equiv \frac{\varsigma (4\varsigma -3u^{2})}{\pi 
}+\frac{vu(2u^{2}-3\varsigma )}{4\sqrt{\pi }}\text{.}
\end{equation*}%
$Q$ is a cubic with positive leading coefficient. It is positive at $h=0$,
by $v<4\sigma _{\varepsilon }/\sqrt{\pi }$, and negative at $h=h^{c}$, since 
$F^{\prime }(h^{c})=0>F^{\prime \prime }(h^{c})$ by the proof of Lemma 2.
One root therefore lies above $h^{c}$, and exactly one in $(0,h^{c})$. Hence 
$x^{\ast \prime }$ is single-dipped on $(\lambda _{x}^{o},1)$, with $x^{\ast
\prime }(\lambda _{x}^{o})=x^{\ast \prime }(1)=0$, and $g^{\prime }=\Delta
m+x^{\ast \prime }$ has at most two roots there. Since the optimum is
interior, it has exactly two, $\lambda _{1}<\lambda _{2}$: $g$ rises to $%
\lambda _{1}$, falls to $\lambda _{2}$, and rises again. The optimum is
therefore $\lambda _{1}$, and unique.
\end{proof}

\bigskip

\begin{proof}[Proof of Proposition 2]
Let $x^{\ast }(\lambda ;\mu )$ solve (\ref{FOC_i_disclosure}) given the
conjecture $\mu $; it is strictly increasing in $\lambda $, strictly
decreasing in $\mu $, and $x^{\ast }(\lambda ;\lambda )=x^{\ast }(\lambda )$%
. Write $A\equiv \Delta m(\lambda -\mu )$ and $B\equiv q(\lambda )-q(\mu )$,
so that $R(\lambda ;\mu )=\frac{1}{2}[A+B]^{+}+\frac{1}{2}[A-B]^{+}$.

\textit{No interior equilibrium.} Fix $\mu <1$. For $\lambda >\mu $, $A>0>B$
and $R=\max \{A,\frac{1}{2}(A+|B|)\}$, which strictly increases in $\lambda $%
, as do $m_{\theta }(\lambda )$ and $x^{\ast }(\lambda ;\mu )$. Since $%
x^{\ast }(\mu ;\mu )=x^{\ast }(\mu )<c^{-1}(v/2)$ by Assumption 4, mixes
slightly above $\mu $ are feasible and strictly preferred, so $\mu $ does
not solve (\ref{FP-C}).

\textit{Cream-skimming.} Let $\mu =1$, so that $q(\mu )=0$ and every $%
\lambda <1$ is feasible, since $x^{\ast }(\lambda ;1)\leq x^{\ast
}(1)<c^{-1}(v/2)$. Relative to $\lambda =1$, a deviation to $\lambda <1$
changes the firm's payoff by%
\begin{equation}
D(\lambda )\equiv \frac{1}{2}\left[ q(\lambda )-(1-\lambda )\Delta m\right]
^{+}-(1-\lambda )\Delta m-e(\lambda )\text{, \ \ }e(\lambda )\equiv x^{\ast
}(1)-x^{\ast }(\lambda ;1)\geq 0\text{.}  \label{D_cs}
\end{equation}%
Since $x^{\ast }(\lambda ;1)=\psi (p(\lambda )v)$ and $\psi ^{\prime
}=1/c^{\prime \prime }$, and since $2[p(1)-p(0)]/q(0)=1/[\sigma
_{\varepsilon }(\sqrt{\sigma _{\eta }^{2}+\sigma _{\varepsilon }^{2}}+\sigma
_{\varepsilon })]$, (\ref{cost_ceiling}) gives $e(\lambda )\geq \left[
p(1)-p(\lambda )\right] \sigma _{\varepsilon }(\sqrt{\sigma _{\eta
}^{2}+\sigma _{\varepsilon }^{2}}+\sigma _{\varepsilon })$. With $u\equiv 
\sqrt{h(\lambda )+\sigma _{\varepsilon }^{2}}\leq \sqrt{\sigma _{\eta
}^{2}+\sigma _{\varepsilon }^{2}}$, $p(1)-p(\lambda )=(u-\sigma
_{\varepsilon })/(2\sqrt{\pi }\sigma _{\varepsilon }u)$ and $q(\lambda
)=(u-\sigma _{\varepsilon })(u+\sigma _{\varepsilon })/(\sqrt{\pi }u)$, so%
\begin{equation*}
2e(\lambda )\geq \frac{(u-\sigma _{\varepsilon })\left( \sqrt{\sigma _{\eta
}^{2}+\sigma _{\varepsilon }^{2}}+\sigma _{\varepsilon }\right) }{\sqrt{\pi }%
u}\geq q(\lambda )\text{.}
\end{equation*}%
Hence $D(\lambda )\leq \frac{1}{2}q(\lambda )-e(\lambda )\leq 0$ for all $%
\lambda $, and $\lambda ^{\ast }=1$ solves (\ref{FP-C}).

\textit{Mixed strategies.} Under a nondegenerate conjecture over $\lambda $,
outside employers post offers $w_{j}$ for each rank $j\in \{H,L\}$. Effort
then solves (\ref{FOC_i_0}) with career premium $w_{H}-w_{L}$, and the
firm's retention rent is as in (\ref{R_C}), with margins taken over these
offers. The firm retains a worker of rank $j$ if and only if its valuation $%
V_{j}(\lambda )=m_{\theta }(\lambda )\pm q(\lambda )$ is at least $w_{j}$.
An outside employer thus acquires him only when $V_{j}(\lambda )<w_{j}$, and
earns $\mathbb{E}[V_{j}\,|\,V_{j}<w_{j}]-w_{j}<0$ whenever this event has
positive probability. Offers therefore cannot exceed the lowest valuation in
the support of the conjecture, and the firm retains every worker. Its
objective is $2m_{\theta }(\lambda )+x$ up to a constant, where effort
solves $c^{\prime }(x)=p(\lambda )[v+w_{H}-w_{L}]^{+}$ and is increasing in $%
\lambda $. The objective strictly increases in $\lambda $. The firm does not
mix, and $\lambda ^{\ast }=1$ is the unique equilibrium.

\textit{Part (a).} Since $R(\lambda ;\lambda )=0$, the firm's
no-certification payoff is $g(1)$, with $g$ from (\ref{Proof_Prop_1_1}).
Under certification the firm solves (\ref{FP}), and $\lambda =1$ is
feasible. Hence $g(\lambda ^{o})\geq g(1)$, strictly if and only if $1\notin
\{\lambda ^{o}\}$, that is, if and only if $m_{\mathcal{C}}<\overline{m}_{%
\mathcal{C}}$ by Proposition 1.

\textit{Part (b).} Let $G(\lambda )\equiv x^{\ast }(\lambda )-c(x^{\ast
}(\lambda ))$. Since $c^{\prime }(x^{\ast })<1$ (Section~\ref{sec3_1}), $%
G^{\prime }=(1-c^{\prime })x^{\ast \prime }$ has the sign of $x^{\ast \prime
}$, so $G$ peaks at $\lambda _{x}^{o}$. By (\ref{S_lambda}),%
\begin{equation*}
S(1)-S(\lambda )=(1-\lambda )\left[ 2\Delta m-\Gamma (\lambda )\right] \text{%
, \ \ }\Gamma (\lambda )\equiv \frac{G(\lambda )-G(1)}{1-\lambda }\text{,}
\end{equation*}%
with $\Gamma (1)\equiv -G^{\prime }(1)=0$. Let $\lambda ^{L}$ maximize $%
\Gamma $ and $\overline{m}_{\mathcal{C}}^{S}\equiv m_{\eta }+\frac{1}{2}%
\Gamma (\lambda ^{L})$. Since $\Gamma (\lambda ^{L})\geq \Gamma (\lambda
_{x}^{o})>0$, $\overline{m}_{\mathcal{C}}^{S}>m_{\eta }$ and $\lambda ^{L}<1$%
. Moreover, $G(\lambda ^{L})>G(1)$ implies $x^{\ast }(\lambda ^{L})>x^{\ast
}(1)$. As $c$ is increasing, $\Gamma (\lambda ^{L})<\left[ x^{\ast }(\lambda
^{L})-x^{\ast }(1)\right] /(1-\lambda ^{L})\leq \overline{\Delta }$ by (\ref%
{m_C_upper}), so $\overline{m}_{\mathcal{C}}^{S}<\overline{m}_{\mathcal{C}}$.

Let $\overline{m}_{\mathcal{C}}^{S}\leq m_{\mathcal{C}}<\overline{m}_{%
\mathcal{C}}$. Then $\lambda ^{o}\in (\lambda _{x}^{o},1)$ and $2\Delta
m\geq \Gamma (\lambda ^{L})\geq \Gamma (\lambda ^{o})$, so $S(1)\geq
S(\lambda ^{o})$. Equality requires $\lambda ^{o}$ to maximize $\Gamma $,
hence $\Gamma ^{\prime }(\lambda ^{o})=0$, that is, $-G^{\prime }(\lambda
^{o})=\Gamma (\lambda ^{o})=2\Delta m$. But the firm's first-order condition
gives $-G^{\prime }(\lambda ^{o})=(1-c^{\prime })\Delta m<2\Delta m$. Hence $%
S(1)>S(\lambda ^{o})$, and the planner strictly prefers no certification.

At $m_{\mathcal{C}}=m_{\eta }$, $m_{\theta }$ is constant, so the firm's
objective is uniquely maximized at $\lambda _{x}^{o}$, and $S(\lambda
_{x}^{o})-S(1)=G(\lambda _{x}^{o})-G(1)>0$. The set $\{\lambda ^{o}\}$ is
upper hemicontinuous in $m_{\mathcal{C}}$, and $S$ is continuous. Hence $%
S(\lambda ^{o})>S(1)$ for every optimal mix when $m_{\mathcal{C}}$ is close
to $m_{\eta }$, and $S(1)>S(\lambda ^{o})$ in a neighborhood of $\overline{m}%
_{\mathcal{C}}^{S}$. Let $\underline{m}_{\mathcal{C}}^{S}$ be the supremum
of the $m$ such that the planner strictly prefers certification for all $m_{%
\mathcal{C}}\in (m_{\eta },m)$. Then $m_{\eta }<\underline{m}_{\mathcal{C}%
}^{S}<\overline{m}_{\mathcal{C}}^{S}$.
\end{proof}

\bigskip

\begin{proof}[Proof of Remark 1]
The steps \textit{No interior equilibrium} and \textit{Mixed strategies} in
the proof of Proposition 2 do not use (\ref{cost_ceiling}). Pure core
training is therefore the only candidate, and it is an equilibrium if and
only if $D(\lambda )\leq 0$ for all $\lambda <1$ in (\ref{D_cs}). Fix $%
\lambda <1$. If $q(\lambda )-2e(\lambda )\leq 3(1-\lambda )\Delta m$, then
either the bracket in (\ref{D_cs}) is nonpositive and $D(\lambda )<0$, or $%
D(\lambda )=\frac{1}{2}q(\lambda )-\frac{3}{2}(1-\lambda )\Delta m-e(\lambda
)\leq 0$. If instead $q(\lambda )-2e(\lambda )>3(1-\lambda )\Delta m$, then $%
q(\lambda )>(1-\lambda )\Delta m$, the bracket is positive, and $D(\lambda
)>0$. Hence $\lambda ^{\ast }=1$ is an equilibrium if and only if $\Delta
m\geq \underline{\Delta }$, where%
\begin{equation*}
\underline{\Delta }\equiv \max_{\lambda }\frac{q(\lambda )-2\left[ x^{\ast
}(1)-x^{\ast }(\lambda ;1)\right] }{3(1-\lambda )}\text{.}
\end{equation*}%
The quotient is continuous on $[0,1)$. Since $h^{\prime }(1)=0$, both $%
q(\lambda )$ and $e(\lambda )$ are of order $(1-\lambda )^{2}$ near $\lambda
=1$, so the quotient extends continuously by $0$ there. The maximum
therefore exists, and $\underline{\Delta }\geq 0$. Under (\ref{cost_ceiling}%
), $q\leq 2e$ and $\underline{\Delta }=0$, as in Proposition 2. For $m_{%
\mathcal{C}}<\underline{m}_{\mathcal{C}}$, no conjecture solves (\ref{FP-C})
and the firm does not mix, so no equilibrium exists. Parts (a) and (b)
compare $g(\lambda ^{o})$ with $g(1)$ and $S(\lambda ^{o})$ with $S(1)$,
which do not involve the no-certification equilibrium.
\end{proof}

\bigskip

\begin{proof}[Proof of Proposition 3]
Let $K_{1}\equiv 4p(0)=2/(\sqrt{\pi }\sqrt{\sigma _{\eta }^{2}+\sigma
_{\varepsilon }^{2}})$ and $K_{2}\equiv 4p(1)=2/(\sqrt{\pi }\,\sigma
_{\varepsilon })$.

\textit{Effort.} By (\ref{theta_i_tao}), $\theta _{i\tau }$ is normal with
mean $\mathbb{E}[\theta _{i\tau }]=\theta _{0}+\tau _{\mathcal{C}}\lambda m_{%
\mathcal{C}}+\tau _{\eta }(1-\lambda )m_{\eta }$, and 
\begin{equation*}
\mathrm{Cov}(\theta _{i\tau },y_{i}-y_{-i})=\tau _{\eta }(1-\lambda
)^{2}\sigma _{\eta }^{2}=\tau _{\eta }h(\lambda )\text{.}
\end{equation*}%
Since $\theta _{i\tau }$ and $y_{i}-y_{-i}$ are jointly normal, with $\alpha 
$ as in (\ref{Alpha}), (\ref{Ex_post_wage_win}) extends to 
\begin{equation*}
\mathbb{E}[\theta _{i\tau }|y_{i}-y_{-i}\gtrless 0]=\mathbb{E}[\theta
_{i\tau }]\pm \frac{\tau _{\eta }h(\lambda )}{\sqrt{2h(\lambda )+2\sigma
_{\varepsilon }^{2}}}\frac{\phi (\alpha )}{1-\Phi (\pm \alpha )}\text{,}
\end{equation*}%
which equals $\mathbb{E}[\theta _{i\tau }]\pm \tau _{\eta }q(\lambda )$ in
the symmetric equilibrium. Proceeding as in the proof of Lemma 1 yields (\ref%
{FOC_i_tao}); since $\tau _{\eta }\leq 1$ scales down the career term in (%
\ref{SOC}), the condition of Lemma 1 again makes $x^{\ast }$ a best reply.
The means cancel from the career premium, so effort does not depend on $m_{%
\mathcal{C}}$, $m_{\eta }$, or $\tau _{\mathcal{C}}$, and $x^{\ast }(\lambda
;1)=x^{\ast }(\lambda )$. Differentiating (\ref{FOC_i_tao}),%
\begin{equation}
x_{\tau _{\eta }}^{\ast }(\lambda ;\tau _{\eta })=\frac{B(\lambda )}{%
c^{\prime \prime }(x^{\ast }(\lambda ;\tau _{\eta }))}\text{, \ \ }B(\lambda
)\equiv \frac{h(\lambda )}{\pi \left[ h(\lambda )+\sigma _{\varepsilon }^{2}%
\right] }=\frac{q(\lambda )}{\sqrt{\pi }\sqrt{h(\lambda )+\sigma
_{\varepsilon }^{2}}}\text{.}  \label{Proof_Prop_3_xtau}
\end{equation}

\textit{Retention.} Since the firm observes only the ranking, it values a
worker at $m_{\theta }(\lambda )\pm q(\lambda )$ by (\ref{w_i_n_2}), and the
market bids $\mathbb{E}[\theta _{i\tau }]\pm \tau _{\eta }q(\lambda )$.
Since $m_{\theta }-\mathbb{E}[\theta _{i\tau }]=\omega $, the firm's margins
are $\omega \pm (1-\tau _{\eta })q$: it always retains the promoted worker
and retains the nonpromoted worker if and only if $\omega \geq (1-\tau
_{\eta })q$. Per-worker profit is $\widehat{\Pi } (\lambda ,\tau )=m_{\theta
}(\lambda )+x^{\ast }(\lambda ;\tau _{\eta })+R(\lambda ,\tau )$, continuous
on a compact domain, so an optimum exists.

\textit{Core transferability.} Effort does not depend on $\tau _{\mathcal{C}%
} $, $R$ is increasing in $\omega $, and $\omega $ strictly decreases in $%
\tau _{\mathcal{C}}$ for $\lambda >0$. Hence $\tau _{\mathcal{C}}^{o}=%
\underline{\tau }_{\mathcal{C}}$ ($\tau _{\mathcal{C}}$ is immaterial at $%
\lambda =0$).

\textit{Profit in }$\tau _{\eta }$\textit{.} Fix $\lambda $ and $\tau _{%
\mathcal{C}}$, and write $a\equiv \lambda (1-\tau _{\mathcal{C}})m_{\mathcal{%
C}}$ and $b\equiv (1-\lambda )m_{\eta }$, so that $\omega =a+(1-\tau _{\eta
})b$ and%
\begin{equation*}
R=\max \left\{ a+(1-\tau _{\eta })b,\ \tfrac{1}{2}a+\tfrac{1}{2}(1-\tau
_{\eta })(b+q)\right\} \text{,}
\end{equation*}%
the second applying when the nonpromoted worker is dismissed. $R$ is convex
and piecewise linear in $\tau _{\eta }$, with slopes $-b$ and $-\frac{1}{2}%
(b+q)$, both at least $-(b+\frac{1}{2}q)$. Hence, for $\tau _{\eta }^{\prime
}>\tau _{\eta }$,%
\begin{equation}
\widehat{\Pi } (\lambda ,\tau _{\eta }^{\prime })-\widehat{\Pi } (\lambda
,\tau _{\eta })\geq \int_{\tau _{\eta }}^{\tau _{\eta }^{\prime }}x_{\tau
_{\eta }}^{\ast }(\lambda ;s)\,ds-(\tau _{\eta }^{\prime }-\tau _{\eta })(b+%
\tfrac{1}{2}q)\text{.}  \label{Proof_Prop_3_slope}
\end{equation}

\textit{Part (a).} Suppose $c^{\prime \prime }\leq K_{1}$. By (\ref%
{Proof_Prop_3_xtau}), 
\begin{equation*}
x_{\tau _{\eta }}^{\ast }\geq \frac{B(\lambda )}{K_{1}}=\tfrac{1}{2}%
q(\lambda )\rho (\lambda )\text{, \ \ }\rho (\lambda )\equiv \frac{\sqrt{%
\sigma _{\eta }^{2}+\sigma _{\varepsilon }^{2}}}{\sqrt{h(\lambda )+\sigma
_{\varepsilon }^{2}}}\geq 1\text{,}
\end{equation*}%
with $\rho (\lambda )>1$ for $\lambda >0$. By (\ref{Proof_Prop_3_slope}), $%
\widehat{\Pi } (\lambda ,\tau _{\eta }^{\prime })-\widehat{\Pi } (\lambda
,\tau _{\eta })\geq (\tau _{\eta }^{\prime }-\tau _{\eta })[G(\lambda )-b]$,
where $G(\lambda )\equiv \frac{1}{2}q(\lambda )[\rho (\lambda )-1]$ is
continuous and positive on $(0,1)$.

Consider first $m_{\eta }=0$, so that $b=0$. Profit is then increasing in $%
\tau _{\eta }$ at every $\lambda $, and strictly increasing for $\lambda \in
(0,1)$. The maximum of $\widehat{\Pi } $ is therefore the maximum over $%
\lambda $ of $\widehat{\Pi } (\lambda ,1,\underline{\tau }_{\mathcal{C}%
})=\theta _{0}+\lambda (2-\underline{\tau }_{\mathcal{C}})m_{\mathcal{C}%
}+x^{\ast }(\lambda )$. This objective strictly increases on $[0,\lambda
_{x}^{o}]$. Moreover, since $(2-\underline{\tau }_{\mathcal{C}})m_{\mathcal{C%
}}<\overline{\Delta }$, by (\ref{m_C_upper}) there is $\widehat{\lambda }<1$
with $(1-\widehat{\lambda })(2-\underline{\tau }_{\mathcal{C}})m_{\mathcal{C}%
}<x^{\ast }(\widehat{\lambda })-x^{\ast }(1)$, so $\widehat{\lambda }$
yields strictly more than $\lambda =1$. Every optimum at $m_{\eta }=0$ thus
has $\lambda \in \lbrack \lambda _{x}^{o},\overline{\lambda }_{0}]$ for some 
$\overline{\lambda }_{0}<1$, and $\tau _{\eta }=1$, so the nonpromoted
worker is retained.

Now let $m_{\eta }>0$. Profit is continuous in $(\lambda ,\tau ,m_{\eta })$
on a compact domain. By the maximum theorem, the solution correspondence is
upper hemicontinuous in $m_{\eta }$. Hence there is $m^{\prime }>0$ such
that every optimum for $m_{\eta }<m^{\prime }$ has $\lambda \in \lbrack
\lambda _{x}^{o}/2,\overline{\lambda }]$, with $\overline{\lambda }\equiv (1+%
\overline{\lambda }_{0})/2<1$. Let $G_{\min }>0$ be the minimum of $G$ on
this interval, and let $\underline{m}_{\eta }\equiv \min \{m^{\prime
},G_{\min }\} $. For $m_{\eta }<\underline{m}_{\eta }$, $b\leq m_{\eta
}<G(\lambda )$ at every optimum, so profit strictly increases in $\tau
_{\eta }$ there. Hence $\tau _{\eta }^{o}=1$, $\lambda _{\tau ^{o}}^{o}\leq 
\overline{\lambda }<1$, and the nonpromoted worker is retained.

\textit{Part (b).} Suppose $c^{\prime \prime }\geq K_{2}$. Consider first
the limiting case $m_{\mathcal{C}}=m_{\eta }=0$, so that $m_{\theta }=\theta
_{0}$ and $\omega =0$. Any choice with $\lambda =1$ yields $\theta
_{0}+x^{\ast }(1)$, since $h(1)=0$. The choice $(\lambda _{x}^{o},\tau
_{\eta }=1)$ yields $\theta _{0}+x^{\ast }(\lambda _{x}^{o})$, which is
larger by Assumption 2. Hence every optimum at $(0,0)$ has $\lambda \leq 
\overline{\lambda }_{0}$ for some $\overline{\lambda }_{0}\in \lbrack
\lambda _{x}^{o},1)$. By the maximum theorem, there is $m^{\prime }>0$ such
that, for $m_{\mathcal{C}}<m^{\prime } $ (recall $m_{\eta }<m_{\mathcal{C}}$%
), every optimum has $\lambda \leq \overline{\lambda }\equiv (1+\overline{%
\lambda }_{0})/2$. On $[0,\overline{\lambda }]$, $q\geq q(\overline{\lambda }%
)>0$ and $\xi (\lambda )\equiv \frac{1}{2}q(\lambda )\left[ 1-\sigma
_{\varepsilon }/\sqrt{h(\lambda )+\sigma _{\varepsilon }^{2}}\right] \geq
\xi _{\min }>0$.

Fix $\lambda \leq \overline{\lambda }$ and $\tau _{\eta }\in (\underline{%
\tau }_{\eta },1]$. By (\ref{Proof_Prop_3_xtau}), $x_{\tau _{\eta }}^{\ast
}\leq B/K_{2}=\frac{1}{2}q-\xi $, so $x^{\ast }(\lambda ;\tau _{\eta
})-x^{\ast }(\lambda ;\underline{\tau }_{\eta })\leq (\tau _{\eta }-%
\underline{\tau }_{\eta })(\frac{1}{2}q-\xi )$. Suppose the nonpromoted
worker is dismissed at $\tau _{\eta }$. Convexity then gives $R(\underline{%
\tau }_{\eta })-R(\tau _{\eta })\geq \frac{1}{2}(\tau _{\eta }-\underline{%
\tau }_{\eta })(b+q)$, hence $\widehat{\Pi } (\lambda ,\underline{\tau }%
_{\eta })-\widehat{\Pi } (\lambda ,\tau _{\eta })\geq (\tau _{\eta }-%
\underline{\tau }_{\eta })\xi >0$. Suppose instead he is retained. Then $%
(1-\tau _{\eta })(q-b)\leq a$, and the effort gain is at most $(1-\underline{%
\tau }_{\eta })(\frac{1}{2}q-\xi )$. Hence%
\begin{equation*}
R(\underline{\tau }_{\eta })-R(\tau _{\eta })\geq \tfrac{1}{2}a+\tfrac{1}{2}%
(1-\underline{\tau }_{\eta })(b+q)-a-(1-\tau _{\eta })b\geq \tfrac{1}{2}(1-%
\underline{\tau }_{\eta })q-\tfrac{1}{2}a-\frac{ab}{q-b}\text{,}
\end{equation*}%
and $\widehat{\Pi } (\lambda ,\underline{\tau }_{\eta })-\widehat{\Pi }
(\lambda ,\tau _{\eta })\geq (1-\underline{\tau }_{\eta })\xi -\frac{1}{2}a-%
\frac{ab}{q-b}$. Since $a\leq m_{\mathcal{C}}$ and $b\leq m_{\eta }<m_{%
\mathcal{C}}$, the right side is positive for all $m_{\mathcal{C}}$ below
some $m^{\prime \prime }>0$.

Let $\widehat{m}_{\mathcal{C}}\equiv \min \{m^{\prime },m^{\prime \prime }\}$%
, lowered if necessary so that $(1-\underline{\tau }_{\eta })(q(\overline{%
\lambda })-m_{\mathcal{C}})>m_{\mathcal{C}}$. For $m_{\mathcal{C}}<\widehat{m%
}_{\mathcal{C}}$, every optimum has $\lambda _{\tau ^{o}}^{o}\leq \overline{%
\lambda }<1$ and $\tau _{\eta }^{o}=\underline{\tau }_{\eta }$. The
nonpromoted worker is dismissed, since $(1-\underline{\tau }_{\eta })(q-b)>a$%
.

\textit{Part (c).} In part (a), every optimum has $\tau ^{o}=(\underline{%
\tau }_{\mathcal{C}},1)$ with both workers retained, so $\{\lambda _{\tau
^{o}}^{o}\}$ is the set of maximizers of $\Pi (\lambda )+\lambda (1-%
\underline{\tau }_{\mathcal{C}})m_{\mathcal{C}}$, where $\Pi $ is the
objective in (\ref{FP}) and (\ref{PC}) is slack. The family $\Pi (\lambda
)+t\lambda m_{\mathcal{C}}$, $t\in \{0,1-\underline{\tau }_{\mathcal{C}}\}$,
has increasing differences in $(\lambda ,t)$, so Milgrom and Shannon's (%
\hyperlink{bib41}{1994}) Monotonicity Theorem gives $\{\lambda _{\tau
^{o}}^{o}\}\geq _{S}\{\lambda ^{o}\}$.

In part (b) with $c(x)=kx^{2}/2$, $k\geq K_{2}$, every optimum has $\tau
^{o}=(\underline{\tau }_{\mathcal{C}},\underline{\tau }_{\eta })$, so $%
\{\lambda _{\tau ^{o}}^{o}\}$ is the set of maximizers of $\Pi (\lambda
)+D(\lambda )$, where $D(\lambda )\equiv x^{\ast }(\lambda ;\underline{\tau }%
_{\eta })-x^{\ast }(\lambda )+R(\lambda ,\tau ^{o})=-(1-\underline{\tau }%
_{\eta })B(\lambda )/k+R(\lambda ,\tau ^{o})$. On $[0,\overline{\lambda }]$
the nonpromoted worker is dismissed, so, with $a$ and $b$ now functions of $%
\lambda $,%
\begin{equation*}
D(\lambda )=\tfrac{1}{2}a(\lambda )+\tfrac{1}{2}(1-\underline{\tau }_{\eta
})b(\lambda )+(1-\underline{\tau }_{\eta })\left[ \tfrac{1}{2}q(\lambda
)-B(\lambda )/k\right] \text{.}
\end{equation*}%
Writing the bracket as a function of $h$, its derivative is $\frac{1}{2}%
q^{\prime }(h)-B^{\prime }(h)/k$. Since $B^{\prime }>0$ and $k\geq K_{2}$,
this is at least $\frac{1}{2}q^{\prime }(h)-B^{\prime }(h)/K_{2}=\xi
^{\prime }(h)$, where 
\begin{equation*}
\xi ^{\prime }(h)=\frac{1}{2\sqrt{\pi }}\frac{\left( \frac{h}{2}+\sigma
_{\varepsilon }^{2}\right) \sqrt{h+\sigma _{\varepsilon }^{2}}-\sigma
_{\varepsilon }^{3}}{(h+\sigma _{\varepsilon }^{2})^{2}}>0\text{ \ for }h>0%
\text{.}
\end{equation*}%
Since $h$ strictly decreases in $\lambda $, the bracket strictly decreases
in $\lambda $, with derivative at most $-\gamma _{\min }$ on $[0,\overline{%
\lambda }]$, for some $\gamma _{\min }>0$. The first two terms of $D$ are
linear in $\lambda $ with slope at most $\frac{1}{2}m_{\mathcal{C}}$. Lower $%
\widehat{m}_{\mathcal{C}}$ further so that $m_{\mathcal{C}}<2(1-\underline{%
\tau }_{\eta })\gamma _{\min }$. Then $D$ strictly decreases on $[0,%
\overline{\lambda }]$. The maximizers of $\Pi $ also lie in $[0,\overline{%
\lambda }]$ for small $m_{\mathcal{C}}$: at $m_{\mathcal{C}}=m_{\eta }=0$
they reduce to $\lambda _{x}^{o}<\overline{\lambda }$, and the
correspondence is upper hemicontinuous. Applying the Monotonicity Theorem on 
$[0,\overline{\lambda }]$ to $\Pi +sD$, $s\in \{0,1\} $, which has
decreasing differences in $(\lambda ,s)$, gives $\{\lambda _{\tau
^{o}}^{o}\}\leq _{S}\{\lambda ^{o}\}$.
\end{proof}

\bigskip

\begin{proof}[Proof of Lemma 3]
Because $T$ is sunk, it affects neither continuation play nor exit. Let $%
V(\lambda ,v)\equiv U(\lambda ,v,0)$. For any $(\lambda ,v)\in \mathcal{Q}$,%
\begin{equation*}
V(\lambda ,v)=m_{\theta }(\lambda )+\frac{v}{2}-c(x^{\ast }(\lambda ,v))>
m_{\theta }(\lambda )\geq \theta _{0}
\end{equation*}%
by Assumption 4, so any contract with $T\geq 0$ dominates the market job. If
a vacancy were unfilled, at least two workers would be unmatched, since $N<M$%
, and they would gain by filling it together, contradicting immunity to pair
deviations. Each firm therefore fills its vacancy regardless of rivals'
offers, so its payoff depends only on its own contract. Limited liability
rules out $T<0$, and profit $\Pi -T$ decreases in $T\geq 0$, so $T^{o}=0$.
Compactness of $\mathcal{Q}$ and continuity of $\Pi $ give existence.
\end{proof}

\bigskip

\begin{proof}[Proof of Lemma 4]
With $N>M$, at most $M$ firms are active, so an inactive rival exists. Let $%
(T,\lambda ,v)$ be an active offer and $\pi \equiv \Pi (\lambda ,v)-T$ its
per-worker profit. Since inactivity yields zero, $\pi \geq 0$. If $\pi >0$,
an inactive rival can post $(T+\epsilon ,\lambda ,v)$, attract a pair from
that firm, and, for $\epsilon <\pi $, earn $\pi -\epsilon >0$ per worker.
Hence $\pi =0$, $T=\Pi (\lambda ,v)$, and workers at that firm receive $%
S(\lambda ,v)$.

If some active offer had $S(\lambda ,v)<\max_{\mathcal{Q}}S$, choose $%
(\lambda ^{\prime },v^{\prime })$ with strictly higher surplus. An inactive
rival posting $\left( \Pi (\lambda ^{\prime },v^{\prime })-\delta ,\lambda
^{\prime },v^{\prime }\right) $ with%
\begin{equation*}
0<\delta <\min \left\{ \Pi (\lambda ^{\prime },v^{\prime }),\,S(\lambda
^{\prime },v^{\prime })-S(\lambda ,v)\right\}
\end{equation*}%
offers that firm's pair $S(\lambda ^{\prime },v^{\prime })-\delta >S(\lambda
,v)$ and earns $\delta >0$, a contradiction. Every active offer therefore
maximizes $S$, and all active firms leave workers $\max_{\mathcal{Q}}S$.

For existence, let $(\lambda ^{c},v^{c})$ maximize $S$ on the compact set $%
\mathcal{Q}$, and let every firm post $(T^{c},\lambda ^{c},v^{c})$ with $%
T^{c}\equiv \Pi (\lambda ^{c},v^{c})$. Workers accept, since $S>\theta _{0}$
on $\mathcal{Q}$, and all firms earn zero. A deviation attracts a pair only
by offering utility above $\max_{\mathcal{Q}}S$, which requires $T>\Pi
(\lambda ,v)$ and a loss. Hence this is an equilibrium with trade.
\end{proof}

\bigskip

\textbf{Lemma A1.} \textit{If }$c^{\prime \prime \prime }\geq 0$\textit{,
the objective in (\ref{FP}), viewed as a function of }$(\lambda ,v)$\textit{%
, has increasing differences on }$\{(\lambda ,v):\lambda \geq \lambda
_{x}^{o}(v)\}$\textit{.}

\begin{proof}[Proof of Lemma A1]
The objective in (\ref{FP}) is $g-\kappa v/2$, and $m_{\theta }$ does not
depend on $v$, so its cross-partial is that of $x^{\ast }(\lambda ,v)=\psi
(F(h(\lambda );v))$:%
\begin{equation}
x_{\lambda v}^{\ast }=\left[ \psi ^{\prime \prime }(F)F_{h}F_{v}+\psi
^{\prime }(F)F_{vh}\right] h^{\prime }\text{.}  \label{x_lambda_v}
\end{equation}%
If $c^{\prime \prime \prime }\geq 0$, then $\psi ^{\prime }>0$ and $\psi
^{\prime \prime }\leq 0$. By (\ref{F_h}), $F_{v}>0$ and $F_{vh}<0$, and $%
F_{h}\geq 0$ for $\lambda \geq \lambda _{x}^{o}(v)$ by the proof of Lemma 2.
Since $h^{\prime }\leq 0$, $x_{\lambda v}^{\ast }\geq 0$ on this set, which
is a sublattice because $\lambda _{x}^{o}(v)$ is increasing in $v$.
\end{proof}

\bigskip

\begin{proof}[Proof of Proposition 4]
Let $V\equiv S-\Pi =m_{\theta }(\lambda )+v/2-c(x^{\ast })$ denote workers'
utility. Differentiating $c^{\prime }(x^{\ast })=F(h(\lambda );v)$ yields $%
x_{v}^{\ast }=F_{v}/c^{\prime \prime }(x^{\ast })>0$, so $\Pi
_{v}=x_{v}^{\ast }-\kappa /2$. By Assumption 3, $x_{v}^{\ast }\leq 1/(2\sqrt{%
\pi }\,\sigma _{\varepsilon }K)=\sqrt{2\pi e}/6$. By the proof of Lemma 2, $%
c^{\prime }(x^{\ast })<2/\pi $. Hence, on $\mathcal{Q}$,%
\begin{equation*}
V_{v}=\frac{1}{2}-c^{\prime }(x^{\ast })x_{v}^{\ast }>\frac{1}{2}-\frac{2}{%
\pi }\frac{\sqrt{2\pi e}}{6}>0\text{.}
\end{equation*}

\emph{Part (a): raise comparison at a common training mix.} Fix $\lambda $
and take $v^{o}\in \mathcal{V}^{o}(\lambda )$ and $v^{c}\in \mathcal{V}%
^{c}(\lambda )$. If $v^{c}<v^{o}$, profit is weakly and $V$ strictly higher
at $v^{o}$, so $S(\lambda ,v^{o})>S(\lambda ,v^{c})$, contradicting
optimality of $v^{c}$. If $v^{o}$ is interior, $\Pi _{v}(\lambda ,v^{o})=0$
and $S_{v}(\lambda ,v^{o})=V_{v}>0$, so $v^{c}>v^{o}$.

\emph{Part (b): training-mix comparison at a common raise.} Fix any $v\in 
\mathcal{V}$ and write $\Pi (\lambda )$, $V(\lambda )$, and $S(\lambda )=\Pi
(\lambda )+V(\lambda )$ for the three functions of the training mix, and
write $\lambda _{x}^{o}\equiv \lambda _{x}^{o}(v)$. Both $\Pi $ and $S$
strictly increase on $[0,\lambda _{x}^{o}]$, so all maximizers lie in $%
[\lambda _{x}^{o},1]$. There, 
\begin{equation*}
V^{\prime }(\lambda )=\Delta m-c^{\prime }(x^{\ast }(\lambda ))x_{\lambda
}^{\ast }(\lambda )\geq \Delta m>0\text{,}
\end{equation*}%
with $\Delta m\equiv m_{\mathcal{C}}-m_{\eta }$. If $\lambda ^{c}<\max
\Lambda ^{o}(v)$, profit is weakly and $V$ strictly higher at $\max \Lambda
^{o}(v)$, contradicting optimality. Hence $\lambda ^{c}\geq \max \Lambda
^{o}(v)$. If $\max \Lambda ^{o}(v)<1$, then $\Pi ^{\prime }=0$ and $%
V^{\prime }>0$ there, so $\lambda ^{c}>\max \Lambda ^{o}(v)$.

\emph{Part (c): joint comparison.} Suppose $c^{\prime \prime \prime }\geq 0$%
, and let $\mathcal{Q}_{x}\equiv \{(\lambda ,v)\in \mathcal{Q}:\lambda \geq
\lambda _{x}^{o}(v)\}$, a sublattice, as shown in the proof of Lemma A1. On $%
\mathcal{Q}_{x}$, $\Pi $ is supermodular by Lemma A1, and so is $S$: since $%
c^{\prime \prime }>0$, $x_{v}^{\ast }>0$, $x_{\lambda }^{\ast }\leq 0$, $%
x_{\lambda v}^{\ast }\geq 0$, and $c^{\prime }(x^{\ast })<1$,%
\begin{equation*}
S_{\lambda v}=-c^{\prime \prime }(x^{\ast })x_{v}^{\ast }x_{\lambda }^{\ast
}+\left[ 1-c^{\prime }(x^{\ast })\right] x_{\lambda v}^{\ast }\geq 0\text{.}
\end{equation*}
Moreover, $V_{\lambda }=\Delta m-c^{\prime }(x^{\ast })x_{\lambda }^{\ast
}\geq \Delta m>0$ on $\mathcal{Q}_{x}$, and $V_{v}>0$ on $\mathcal{Q}$.
Hence $V(\lambda ^{\prime },v^{\prime })\geq V(\lambda ,v)$ for any $%
(\lambda ^{\prime },v^{\prime })\geq (\lambda ,v)$ in $\mathcal{Q}_{x}$: $V$
increases from $(\lambda ,v)$ to $(\lambda ^{\prime },v)$, which lies in $%
\mathcal{Q}_{x}$, and then to $(\lambda ^{\prime },v^{\prime })$. Let $%
\mathcal{S}^{o}\equiv \{(\lambda ^{o},v^{o})\}$ and $\mathcal{S}^{c}\equiv
\{(\lambda ^{c},v^{c})\}$ denote the solution sets of (\ref{FP-M}) and of
Lemma 4. Proposition 1 and the first step of part (b) place both in $%
\mathcal{Q}_{x}$, so each is also the solution set of the corresponding
problem restricted to $\mathcal{Q}_{x}$. Applying Milgrom and Shannon's (%
\hyperlink{bib41}{1994}) Monotonicity Theorem to $\Pi +tV$ on $\mathcal{Q}%
_{x}$, $t\in \{0,1\}$, yields $\mathcal{S}^{c}\geq _{S}\mathcal{S}^{o}$.
\end{proof}

\bigskip

\begin{proof}[Proof of Remark 2]
(a) Since $T_{j}$ is sunk at $t=1\mathrm{a}$, given a conjecture $\mu $ the
firm chooses $\lambda $ to maximize $m_{\theta }(\lambda )+x^{\ast }(\lambda
;\mu ,v_{j})+R(\lambda ;\mu )$ subject to (\ref{PC}), which is (\ref{FP-C})
at the raise $v_{j}$. The arguments of Proposition 2 and Remark 1 therefore
apply at each raise.

(b) Fix $v$. By the argument of Lemma 4, competing firms choose the mix that
maximizes $S(\cdot ,v)$, as the constrained planner does. Certification is
therefore strictly valuable to competing firms exactly when $\lambda =1$
does not maximize $S(\cdot ,v)$. Then every competitive maximizer has $%
\lambda ^{c}<1$, and Proposition 4(b) implies $\max \Lambda ^{o}(v)\leq
\lambda ^{c}<1$. By Proposition 2(a), certification is then also strictly
valuable to a monopsonist facing the same raise.
\end{proof}

\bigskip

\begin{proof}[Proof of Remark 3]
A worker the incumbent does not match produces $\theta _{i\tau }$ at an
outside employer, and wages cancel in surplus. By the \textit{Retention}
step of the proof of Proposition 3, match surplus is therefore%
\begin{equation*}
W(\lambda ,\tau )\equiv S(\lambda ;\tau _{\eta })+\tfrac{1}{2}\left[ (1-\tau
_{\eta })q(\lambda )-\omega (\lambda )\right] ^{+}\text{,}
\end{equation*}%
where $S(\lambda ;\tau _{\eta })$ is (\ref{S_lambda}) with effort $x^{\ast
}(\lambda ;\tau _{\eta })$.

\textit{Core skills.} $S(\lambda ;\tau _{\eta })$ does not depend on $\tau _{%
\mathcal{C}}$, and $\omega $ strictly decreases in $\tau _{\mathcal{C}}$ for 
$\lambda >0$. Hence $W$ is increasing in $\tau _{\mathcal{C}}$, and strictly
increasing under up-or-out, where the option term is positive ($\tau _{%
\mathcal{C}}$ is immaterial at $\lambda =0$).

\textit{Full transferability.} Suppose $c^{\prime \prime }\leq (1-\gamma
)K_{1}$, with $K_{1}$ and $K_{2}$ as in the proof of Proposition 3. Fix $%
\lambda $ and $\tau _{\eta }<1$. Since $\omega \geq 0$, the last term of $W$
is at most $\frac{1}{2}(1-\tau _{\eta })q$. Effort rises with $\tau _{\eta }$%
, and $c^{\prime }(x^{\ast }(\lambda ;\tau _{\eta }))\leq c^{\prime
}(x^{\ast }(\lambda ;1))\leq \gamma $. By (\ref{Proof_Prop_3_xtau}) and the
curvature condition,%
\begin{equation*}
S(\lambda ;1)-S(\lambda ;\tau _{\eta })\geq (1-\gamma )\left[ x^{\ast
}(\lambda ;1)-x^{\ast }(\lambda ;\tau _{\eta })\right] \geq (1-\tau _{\eta })%
\frac{B(\lambda )}{K_{1}}\geq \frac{1}{2}(1-\tau _{\eta })q(\lambda )\text{.}
\end{equation*}%
Hence $\tau _{\eta }=1$ maximizes $W$ at every $\lambda $, for every $%
m_{\eta }$ and $\tau _{\mathcal{C}}$. Both workers are then retained.

\textit{Up-or-out.} Suppose $c^{\prime \prime }\geq (1-\underline{\gamma }%
)K_{2}$. Since $c^{\prime }(x^{\ast })\geq p(\lambda )v\geq \underline{%
\gamma }$, by (\ref{Proof_Prop_3_xtau}),%
\begin{equation*}
S_{\tau _{\eta }}=\left( 1-c^{\prime }(x^{\ast })\right) \frac{B(\lambda )}{%
c^{\prime \prime }(x^{\ast })}\leq \frac{B(\lambda )}{K_{2}}=\tfrac{1}{2}%
q(\lambda )-\xi (\lambda )\text{,}
\end{equation*}%
with $\xi $ as in the proof of Proposition 3. In the limiting case $m_{%
\mathcal{C}}=m_{\eta }=0$, any contract with $\lambda =1$ is dominated by $%
(\lambda _{x}^{o}(v),\tau _{\eta }=1)$ at the same raise, since effort is
higher and $x-c(x)$ is increasing. By the maximum theorem, every optimum
then has $\lambda \leq \overline{\lambda }$ for some $\overline{\lambda }<1$
when $m_{\mathcal{C}}$ is small, and on $[0,\overline{\lambda }]$, $q\geq
q_{\min }>0$ and $\xi \geq \xi _{\min }>0$. Set $\tau _{\mathcal{C}}=1$,
which is without loss by the previous step, and let $b\equiv (1-\lambda
)m_{\eta }$. For $m_{\mathcal{C}}<\min \{q_{\min },2\xi _{\min }\}$, the
option term is $\frac{1}{2}(1-\tau _{\eta })(q-b)$, so $W_{\tau _{\eta
}}\leq \frac{1}{2}b-\xi <0$. Every optimum therefore has $\tau _{\eta }=%
\underline{\tau }_{\eta }$ and dismisses the nonpromoted worker, and $\tau _{%
\mathcal{C}}=1$ is strictly optimal for $\lambda >0$.
\end{proof}

\bigskip

\textbf{Lemma A2.} \textit{Let }$\overline{z}\equiv \mathbb{E}[H]=1/\sqrt{%
\pi }$\textit{\ and }$X\equiv H-\overline{z}$\textit{. Then }$\mathbb{E}%
[(X-d)^{+}]>\mathbb{E}[(-X-d)^{+}]$\textit{\ for every }$d>0$\textit{.
Consequently, }$d_{L}^{\ast }(\rho )>d_{H}^{\ast }(\rho )$\textit{\ for
every }$\rho \in (0,1)$\textit{.}

\begin{proof}[Proof of Lemma A2]
Since $L\overset{d}{=}-H$, the two shortfalls in (\ref{ZP}) are $G_{H}(d)=%
\mathbb{E}[(-X-d)^{+}]$ and $G_{L}(d)=\mathbb{E}[(X-d)^{+}]$. Let $%
D(d)\equiv G_{L}(d)-G_{H}(d)$. Then $D(0)=\mathbb{E}[X]=0$, $D(d)\rightarrow
0$ as $d\rightarrow \infty $, and, with $F_{H}(z)=\Phi (z)^{2}$,%
\begin{equation*}
D^{\prime }(d)=\Pr \{X<-d\}-\Pr \{X>d\}=\Phi (\overline{z}-d)^{2}+\Phi (%
\overline{z}+d)^{2}-1\equiv u(d)\text{.}
\end{equation*}%
It suffices to show that $u$ is positive on $(0,d_{0})$ and negative on $%
(d_{0},\infty )$ for some $d_{0}>0$. Then $D$ strictly increases from $0$ on 
$(0,d_{0})$ and strictly decreases toward its limit $0$ thereafter, so $D>0$
on $(0,\infty )$.

First, $u(0)=2\Phi (\overline{z})^{2}-1>0$, because $\Phi (\overline{z}%
)=\Phi (0.564)=0.714>1/\sqrt{2}$. Second, $u(d)\rightarrow 0$ as $%
d\rightarrow \infty $. Third, using $\phi (\overline{z}+d)=\phi (\overline{z}%
-d)e^{-2\overline{z}d}$, write%
\begin{equation*}
u^{\prime }(d)=2\Phi (\overline{z}-d)\phi (\overline{z}-d)\left[ e^{\ell
(d)}-1\right] \text{, \ \ \ }\ell (d)\equiv \log \Phi (\overline{z}+d)-2%
\overline{z}d-\log \Phi (\overline{z}-d)\text{,}
\end{equation*}%
so that $u^{\prime }$ has the sign of $\ell $. Now $\ell (0)=0$, and $\ell
(d)\rightarrow \infty $ as $d\rightarrow \infty $, since $-\log \Phi (%
\overline{z}-d)$ grows like $d^{2}/2$. Moreover, $\ell ^{\prime }(d)=\Lambda
(\overline{z}+d)+\Lambda (\overline{z}-d)-2\overline{z}$, where $\Lambda
\equiv \phi /\Phi $ is the inverse Mills ratio, which is decreasing and
strictly convex. By convexity, $\Lambda (\overline{z}+d)+\Lambda (\overline{z%
}-d)$ is strictly increasing in $d\geq 0$. It equals $2\Lambda (\overline{z}%
)=0.953<2\overline{z}=1.128$ at $d=0$ and diverges as $d\rightarrow \infty $%
, since $\Lambda (z)\sim -z$ as $z\rightarrow -\infty $. Hence $\ell
^{\prime }$ changes sign exactly once, from negative to positive, and there
is $d_{1}>0$ with $\ell <0$ on $(0,d_{1})$ and $\ell >0$ on $(d_{1},\infty )$%
. Thus $u$ strictly decreases on $(0,d_{1})$ from $u(0)>0$ and strictly
increases on $(d_{1},\infty )$ toward the limit $0$, so $u<0$ on $%
[d_{1},\infty )$. Hence $u$ has exactly one zero $d_{0}\in (0,d_{1})$,
crossing from positive to negative, as required.

For the second statement, fix $\rho \in (0,1)$ and let $\Psi _{R}(d)\equiv
\rho d-(1-\rho )G_{R}(d)$, strictly increasing with root $d_{R}^{\ast }>0$,
since $\Psi _{R}(0)=-(1-\rho )G_{R}(0)<0$. Then $\Psi _{L}(d_{H}^{\ast
})=(1-\rho )\left[ G_{H}(d_{H}^{\ast })-G_{L}(d_{H}^{\ast })\right] <0$, so $%
d_{L}^{\ast }>d_{H}^{\ast }$.
\end{proof}

\bigskip

\begin{proof}[Proof of Lemma 5]
Let $G_{R}(d)\equiv \mathbb{E}[(\mathbb{E}[R]-d-R)^{+}]$, the shortfall in (%
\ref{ZP}).

\textit{Part (a).} The left side of (\ref{ZP}) is strictly increasing in $d$
from $0$. Its right side is continuous, strictly decreasing, and positive at 
$d=0$, and it vanishes as $d\rightarrow \infty $. A unique root $d_{R}^{\ast
}>0 $ follows. Rewrite (\ref{ZP}) as $G_{R}(d)/d=\rho /(1-\rho )$. The left
side is strictly decreasing in $d$, so $d_{R}^{\ast }$ strictly decreases in 
$\rho $. It vanishes as $\rho \rightarrow 1$ and grows without bound as $%
\rho \rightarrow 0$, since $G_{R}(d)>0$ for every finite $d$. Lemma A2 gives 
$d_{L}^{\ast }>d_{H}^{\ast }$.

\textit{Part (b).} The firm retains a nonseparated worker of rank $R$ when $%
R\geq \mathbb{E}[R]-d_{R}^{\ast }$, paying $m_{\theta }+\delta (\mathbb{E}%
[R]-d_{R}^{\ast })$ for a valuation $m_{\theta }+\delta R$. Its expected
profit is therefore $(1-\rho )\delta \,\mathbb{E}[(R-\mathbb{E}%
[R]+d_{R}^{\ast })^{+}]$. Since $\mathbb{E}[(R-\mathbb{E}%
[R]+d)^{+}]=d+G_{R}(d)$ and, by (\ref{ZP}), $(1-\rho )G_{R}(d_{R}^{\ast
})=\rho \,d_{R}^{\ast }$, the profit equals $\delta \left[ (1-\rho
)d_{R}^{\ast }+\rho d_{R}^{\ast }\right] =\delta d_{R}^{\ast }$. Every
worker of rank $R$ is paid $m_{\theta }+\delta (\mathbb{E}[R]-d_{R}^{\ast })$%
, while his symmetric-information wage is $m_{\theta }+\delta \mathbb{E}[R]$
by (\ref{w_i_n_2}). His wage reduction is therefore $\delta d_{R}^{\ast }$,
equal to the firm's profit. Every worker produces $\theta _{i}$ in period 2
wherever he is employed and the market earns zero profit, so period-2
surplus is $2m_{\theta }$ regardless of $\rho $. Averaging over the two
ranks, the expected rent per worker is $\delta \overline{d}$, with $%
\overline{d}\equiv (d_{H}^{\ast }+d_{L}^{\ast })/2$, and workers' expected
period-2 wage is $m_{\theta }-\delta \overline{d}$.

\textit{Part (c).} Since $\mathbb{E}[H]=-\mathbb{E}[L]=\overline{z}$, the
premium is $\delta \left( 2\overline{z}+d_{L}^{\ast }-d_{H}^{\ast }\right)
=\chi (\rho )\cdot 2q(\lambda )$, where $\delta \overline{z}=q(\lambda )$ is
the symmetric-information half-premium in (\ref{w_i_n_2}). Effort affects
neither $s_{i}$ nor the offers. Substituting into (\ref{FOC_i_0}) thus
scales the career term of (\ref{FOC_i}) by $\chi (\rho )$, and Lemma A2
gives $\chi >1$. Lemma 1's concavity condition continues to hold: $\chi $
scales the career term in (\ref{SOC}), and since $h/(h+\sigma _{\varepsilon
}^{2})^{3/2}\leq 2/(3\sqrt{3}\sigma _{\varepsilon })$, the bound in that
proof remains valid for $\chi \leq 3\sqrt{3}/2\approx 2.6$, which holds for
every $\rho \geq 0.07$ by the proof of Proposition 5.
\end{proof}

\bigskip

\begin{proof}[Proof of Proposition 5]
Let $\{\lambda ^{o,A}\}$ and $\{\lambda ^{c,A}\}$ denote the optimal mixes
under asymmetric information when $N<M$ and $N>M$. We show $\{\lambda
^{o,A}\}\leq _{S}\{\lambda ^{o}\}$ and $\{\lambda ^{c,A}\}\leq _{S}\{\lambda
^{c}\}$. Under quadratic cost, $x^{\ast }(\lambda ;\chi )=[p(\lambda )v+\chi
B(\lambda )]/k$ by Lemma 5(c) and (\ref{FOC_i}), where $B(\lambda
)=2p(\lambda )q(\lambda )$ is as in (\ref{Proof_Prop_3_xtau}).

\textit{Vacancies scarce.} Per-worker profit is $\Pi ^{A}(\lambda
)=m_{\theta }(\lambda )+x^{\ast }(\lambda ;\chi )+\delta (\lambda )\overline{%
d}-\kappa v/2$ by Lemma 5(b). Hence%
\begin{equation*}
\Pi ^{A}(\lambda )-\Pi (\lambda )=(\chi -1)\frac{B(\lambda )}{k}+\delta
(\lambda )\overline{d}\text{,}
\end{equation*}%
which is strictly decreasing in $\lambda $ on $[0,1)$, since $B$ and $\delta 
$ are and $\chi -1,\overline{d}>0$. The family $\Pi +t(\Pi ^{A}-\Pi )$, $%
t\in \{0,1\}$, therefore has decreasing differences in $(\lambda ,t)$.
Milgrom and Shannon's (\hyperlink{bib41}{1994}) Monotonicity Theorem gives $%
\left\{ \lambda ^{o,A}\right\} \leq _{S}\left\{ \lambda ^{o}\right\} $.

\textit{Workers scarce.} Active firms maximize match surplus by Lemma 4. The
rent is a transfer (proof of Lemma 5(b)) and cancels in $S=\Pi +V$. Hence $%
S^{A}-S$ is the change in $x-c(x)$ as effort rises from $x^{\ast }(\lambda
;1)$ to $x^{\ast }(\lambda ;\chi )$:%
\begin{equation*}
S^{A}(\lambda )-S(\lambda )=(\chi -1)\frac{B(\lambda )}{k}\left[ 1-p(\lambda
)v-\tfrac{1+\chi }{2}B(\lambda )\right] \text{.}
\end{equation*}%
Its derivative in $\lambda $ is proportional to $B^{\prime }\left[
1-pv-(1+\chi )B\right] -Bp^{\prime }v$. Here $B^{\prime }<0<p^{\prime }$, so
the expression is negative whenever $pv+(1+\chi )B\leq 1$. Let $\nu \equiv
\sigma _{\varepsilon }/\sqrt{h+\sigma _{\varepsilon }^{2}}\in (0,1]$. Then $%
B=(1-\nu ^{2})/\pi $, and $pv<2\nu /\pi $ by Assumption 2. Hence%
\begin{equation*}
pv+(1+\chi )B<\frac{2\nu +(1+\chi )(1-\nu ^{2})}{\pi }\leq \frac{1}{\pi }%
\left[ (1+\chi )+\frac{1}{1+\chi }\right] \text{,}
\end{equation*}%
where the second inequality maximizes over $\nu $, at $\nu =1/(1+\chi )$.
The right side is at most $1$ if and only if $\chi \leq \overline{\chi }%
\equiv \frac{1}{2}\left( \pi +\sqrt{\pi ^{2}-4}\right) -1\approx 1.782$.
Finally, $\chi (\rho )<1+\frac{\sqrt{\pi }}{2}d_{L}^{\ast }(\rho )$, since $%
d_{H}^{\ast }>0$, and $d_{L}^{\ast }$ decreases in $\rho $ by Lemma 5(a).
Because $d_{L}^{\ast }(0.07)=0.875<2(\overline{\chi }-1)/\sqrt{\pi }=0.883$, 
$\chi (\rho )<\overline{\chi }$ for every $\rho \geq 0.07$. The gap $S^{A}-S 
$ is then decreasing in $\lambda $, and the same argument gives $\{\lambda
^{c,A}\}\leq _{S}\{\lambda ^{c}\}$.
\end{proof}

\section*{Appendix B: Additional results}

\setcounter{equation}{0}\renewcommand{\theequation}{B-\arabic{equation}}

This appendix collects results that are cited in the text but not used in
the proofs of Appendix A.

\textbf{Lemma B1.} \textit{If (\ref{PC}) holds strictly, full participation
is the unique equilibrium of the participation stage.}

\begin{proof}[Proof of Lemma B1]
Fix $\lambda $ and let $\Delta \equiv v/2-c(x^{\ast }(\lambda ))$, which is
positive when (\ref{PC}) holds strictly. A worker who leaves earns $%
m_{\theta }(\lambda )$. If both workers stay, the continuation is the
tournament of Lemma 1, and each expects $m_{\theta }(\lambda )+\Delta $. If
only one stays, he is promoted without effort, and since his promotion is
uninformative, he earns $m_{\theta }(\lambda )+v$. Staying thus gains a
worker $\beta \Delta +(1-\beta )v>0$ when his coworker stays with
probability $\beta \in \lbrack 0,1]$: it is strictly dominant, and full
participation is the unique equilibrium.
\end{proof}

\bigskip

\textbf{Proposition B1.} \textit{Suppose that promotion assigns the winner
to a job in which his skill returns }$r\geq 1$\textit{\ and that only the
incumbent has this higher-return post. Let }$\left\{ \lambda ^{o}(r)\right\} 
$\textit{\ denote the solutions of (\ref{FP-R}) below. Then equilibrium
wages and effort are as in the baseline, and:}

\begin{itemize}
\item[\textbf{(a)}] \textit{there exists }$\overline{r}>1$\textit{\ such
that }$\lambda ^{o}(r)>\lambda _{x}^{o}$\textit{\ for every solution and all 
}$1\leq r<\overline{r}$\textit{;}

\item[\textbf{(b)}] \textit{if }$c(x)=kx^{2}/2$\textit{\ and }$m_{\eta }<m_{%
\mathcal{C}}<\overline{m}_{\mathcal{C}}$\textit{, then }$\lambda
^{o}(r)<\lambda ^{o}(1)$\textit{\ for all }$r>1$\textit{\ sufficiently close
to }$1$\textit{.}
\end{itemize}

\begin{proof}[Proof of Proposition B1]
We use $\Delta m$, $g$, and $\varsigma $ from the proof of Proposition 1.
Only the incumbent can assign the winner to the higher-return post, and the
market observes only the promotion outcome. The market therefore offers $%
w^{\pm }$ from (\ref{w_i_n_2}), and the firm matches them. Hence (\ref{FOC_i}%
) and $x^{\ast }(\lambda )$ are unchanged. The firm's additional profit is $%
(r-1)\mathbb{E}[\theta _{i}|\text{win}]$, with $\mathbb{E}[\theta _{i}|\text{%
win}]=m_{\theta }+q$ by (\ref{w_i_n_2}), and it solves%
\begin{equation}
\max_{\lambda \in \lbrack 0,1]}\pi _{r}(\lambda )\equiv 2g(\lambda )+(r-1) 
\left[ m_{\theta }(\lambda )+q(\lambda )\right] \text{.}  \tag{FP-R}
\label{FP-R}
\end{equation}

\textit{Part (a).} The objective $\pi _{r}$ is continuous in $(\lambda ,r)$,
and at $r=1$ every solution lies in $(\lambda _{x}^{o},1]$ by Proposition 1.
By the maximum theorem, the solution correspondence is upper hemicontinuous
at $r=1$. Since $(\lambda _{x}^{o},1]$ is open in $[0,1] $, the solutions
remain in it for all $r$ below some $\overline{r}>1$.

\textit{Part (b).} By Proposition 1 and its proof, $\lambda _{1}\equiv
\lambda ^{o}(1)\in (\lambda _{x}^{o},1)$ is unique and is the lower of the
two roots of $g^{\prime }=0$. It therefore lies strictly before the bottom
of the dip in $x^{\ast \prime }$, where $Q<0$, so $g^{\prime \prime
}(\lambda _{1})=x^{\ast \prime \prime }(\lambda _{1})<0$. By upper
hemicontinuity, solutions for $r$ near $1 $ are close to $\lambda _{1}$,
hence interior. By the implicit function theorem, the solution is then
unique and differentiable in $r$, with%
\begin{equation*}
\left. \frac{d\lambda ^{o}}{dr}\right\vert _{r=1}=-\frac{\Delta m+q^{\prime
}(\lambda _{1})}{2g^{\prime \prime }(\lambda _{1})}\text{.}
\end{equation*}%
Using $g^{\prime }(\lambda _{1})=0$, the numerator equals $q^{\prime
}-x^{\ast \prime }=h^{\prime }(\lambda _{1})\left[ q_{h}-F_{h}/k\right] $,
evaluated at $h_{1}\equiv h(\lambda _{1})>0$. Since $h^{\prime }(\lambda
_{1})<0$, it suffices to show $F_{h}<kq_{h}$ at $h_{1}$. The baseline
first-order condition gives $\Delta m(1-\lambda _{1})=2h_{1}F_{h}(h_{1})/k$.
Because $g(\lambda _{1})\geq g(1)$, this is at most $\left[ F(h_{1})-F(0)%
\right] /k$. The prize term of $F$ decreases in $h$, so this is in turn at
most $h_{1}/\left[ k\pi (h_{1}+\varsigma )\right] $. Hence $F_{h}(h_{1})\leq
1/\left[ 2\pi (h_{1}+\varsigma )\right] $, and with $q_{h}=(h+2\varsigma )/%
\left[ 2\sqrt{\pi }(h+\varsigma )^{3/2}\right] $,%
\begin{equation*}
\frac{F_{h}}{kq_{h}}\leq \frac{\sqrt{h_{1}+\varsigma }}{\sqrt{\pi }%
\,k\,(h_{1}+2\varsigma )}\leq \frac{1}{2\sqrt{\pi }\,k\,\sigma _{\varepsilon
}}\leq \frac{\sqrt{2\pi e}}{6}<1\text{,}
\end{equation*}%
where the second step maximizes over $h_{1}\geq 0$ and the last uses $k\geq
K $ (Assumption 3).
\end{proof}

\bigskip

\textbf{Proposition B2.} \textit{Suppose the firm chooses the training mix
and an allocation }$(v^{+},v^{-})$\textit{\ of the fixed raise budget }$v$%
\textit{\ between the promoted and the nonpromoted worker, with }$v^{+}\geq
v^{-}\geq 0$\textit{\ and }$v^{+}+v^{-}=v$\textit{. Then every optimum
awards the entire raise to the promoted worker, }$v^{+}=v$\textit{.}

\begin{proof}[Proof of Proposition B2]
Only the spread $\Delta v\equiv v^{+}-v^{-}\in \lbrack 0,v]$ affects
incentives. Equilibrium effort $x^{\ast }(\lambda ;\Delta v)$ solves (\ref%
{FOC_i}) with $v$ replaced by $\Delta v$, and it is strictly increasing in $%
\Delta v$. Each worker's expected prize is $v/2$ under every allocation, so (%
\ref{PC}) is unchanged. It holds because $x^{\ast }(\lambda ;\Delta v)\leq
x^{\ast }(\lambda ;v)<c^{-1}(v/2)$ by Assumption 4. The raise costs $\kappa v
$ under every allocation. The firm's objective, $m_{\theta }(\lambda
)+x^{\ast }(\lambda ;\Delta v)-\kappa v/2$, is therefore uniquely maximized
at $\Delta v=v$ for every $\lambda $.
\end{proof}

\bigskip

\textbf{Lemma B2.} \textit{Let }$N>M$\textit{, and let each firm also post
terms }$(T_{1},\lambda _{1},v_{1})\in \mathbb{R}_{+}\times \lbrack
0,1]\times \mathcal{V}$\textit{\ for a lone recruit, who is promoted by
default. Then no lone recruit is trained in equilibrium, and Lemma 4 holds.}

\begin{proof}[Proof of Lemma B2]
A lone recruit exerts no effort and is paid $m_{\theta }(\lambda _{1})$ in
period 2. The surplus he generates is $S_{1}(\lambda _{1},v_{1})=2m_{\theta
}(\lambda _{1})-(\kappa -1)v_{1}$. Since $c(x^{\ast })<x^{\ast }$ and $%
\kappa \geq 1$,%
\begin{equation*}
S(\lambda ,v)-S_{1}(\lambda ,v)=x^{\ast }-c(x^{\ast })+\frac{(\kappa -1)v}{2}%
>0\text{ on }\mathcal{Q}\text{,}
\end{equation*}%
and hence $\max_{\mathcal{Q}}S_{1}<\max_{\mathcal{Q}}S\equiv \overline{S}$.
Suppose a lone recruit $i$ is trained at firm $j$ on terms $(T_{1},\lambda
_{1},v_{1})$, with utility $u_{i}=T_{1}+m_{\theta }(\lambda _{1})+v_{1}$ and
firm profit $\pi _{j}=S_{1}(\lambda _{1},v_{1})-u_{i}\geq 0$. Since paired
workers are even in number, another worker $k$ is outside a pair; relabeling
if necessary, $u_{i}\geq u_{k}$. Let firm $j$ post pair terms with the same
mix and raise and the transfer $T=T_{1}+v_{1}/2+c(x^{\ast })+\epsilon >0$,
which leave each worker $u_{i}+\epsilon $. Both accept, and the firm earns $%
2[\pi _{j}+S(\lambda _{1},v_{1})-S_{1}(\lambda _{1},v_{1})-\epsilon ]>\pi
_{j}$ for small $\epsilon $, a contradiction. No lone recruit is therefore
trained, and the proof of Lemma 4 applies. In the equilibrium constructed
there, attracting a single worker requires leaving him more than $\overline{S%
}>\max_{\mathcal{Q}}S_{1}$, a loss.
\end{proof}

\section*{Appendix C: General distributions}

\setcounter{equation}{0}\renewcommand{\theequation}{C-\arabic{equation}}

This appendix shows which properties of equilibrium effort in Section~\ref%
{sec3_1} depend on the normal specification. Let $\eta _{i}=m_{\eta }+\sigma
_{\eta }\zeta _{i}$ in (\ref{theta_i}), where $(\zeta _{1},\zeta _{2})$ is
exchangeable, that is, distributed as $(\zeta _{2},\zeta _{1})$, with mean
zero, unit variance, finite fourth moment, and $\zeta _{1}\neq \zeta _{2}$
with positive probability. Let $(\varepsilon _{1},\varepsilon _{2})$ in (\ref%
{Output_i}) be likewise exchangeable and independent of $(\zeta _{1},\zeta
_{2})$. Write $\Delta \zeta \equiv \zeta _{1}-\zeta _{2}$, $\Delta
\varepsilon \equiv \varepsilon _{1}-\varepsilon _{2}$, and $s\equiv
(1-\lambda )\sigma _{\eta }\in \lbrack 0,\sigma _{\eta }]$, so that the
skill difference is $\theta _{1}-\theta _{2}=s\Delta \zeta $. Unlike in the
normal case, where every pure-strategy equilibrium is symmetric (Lemma 1),
we restrict attention to symmetric equilibria here and assume one exists at
every training mix. The output difference is then $\Delta y\equiv s\Delta
\zeta +\Delta \varepsilon $. By exchangeability, $\Delta \zeta $ and $\Delta
\varepsilon $ are symmetrically distributed about zero. We assume that $%
\Delta \varepsilon $ has a density $f_{\Delta \varepsilon }$ that is
single-peaked at zero, with $f_{\Delta \varepsilon }^{\prime }<0$ on $%
(0,\infty )$, and twice continuously differentiable with bounded second
derivative and $f_{\Delta \varepsilon }^{\prime \prime }(0)<0$. The skill
distribution is otherwise unrestricted; it may be skewed or discrete. Noise
may include a shock common to both workers, which the output difference
removes. The condition on $f_{\Delta \varepsilon }$ holds for normal,
logistic, Laplace, and Student-$t$ noise, and for extreme-value noise, whose
difference is logistic. Define%
\begin{equation*}
p(s)\equiv f_{\Delta y}(0)=\mathbb{E}\left[ f_{\Delta \varepsilon }(s\Delta
\zeta )\right] \text{, \ \ \ }q(s)\equiv s\,\mathbb{E}\left[ \Delta \zeta
F_{\Delta \varepsilon }(s\Delta \zeta )\right] \text{,}
\end{equation*}%
the marginal probability of winning and the reputational gain upon
promotion. In the normal case, $s^{2}=h(\lambda )$, and $p$ and $q$ are
those of Section~\ref{sec3_1}.

\textbf{Lemma C1.} \textit{In a symmetric equilibrium, }$w^{\pm }=m_{\theta
}(\lambda )\pm q(s)$\textit{, and effort solves}%
\begin{equation*}
p(s)[v+2q(s)]=c^{\prime }(x^{\ast })\text{.}
\end{equation*}

\begin{proof}[Proof of Lemma C1]
Since the workers are ex ante identical, the expected skills of the winner
and the loser, $w^{+}$ and $w^{-}$, do not depend on who wins. The two
skills sum to $\theta _{1}+\theta _{2}$ in either case, so $w^{+}+w^{-}=%
\mathbb{E}[\theta _{1}+\theta _{2}]=2m_{\theta }(\lambda )$. Moreover, $%
w^{+}-w^{-}=\mathbb{E}[\theta _{1}-\theta _{2}\,|\,\Delta y>0]=s\,\mathbb{E}%
[\Delta \zeta \,|\,\Delta y>0]$, as the common component cancels. Since $\Pr
\{\Delta y>0\}=\frac{1}{2}$, $w^{\pm }=m_{\theta }(\lambda )\pm s\,\mathbb{E}%
[\Delta \zeta \mathbf{1}\{\Delta y>0\}]=m_{\theta }(\lambda )\pm q(s)$,
using $\Pr \{\Delta \varepsilon >-sz\}=F_{\Delta \varepsilon }(sz)$. Worker $%
i$ wins with probability $\Pr \{\Delta y+x_{i}-x^{\ast }>0\}$, whose
derivative at $x_{i}=x^{\ast }$ is $f_{\Delta y}(0)=p(s)$.
\end{proof}

\textbf{Lemma C2.} $q(0)=0$\textit{\ and }$q$\textit{\ is strictly
increasing; }$p$\textit{\ is strictly decreasing.}

\begin{proof}[Proof of Lemma C2]
Since $\Delta \zeta $ is symmetric about zero and $F_{\Delta \varepsilon
}(-x)=1-F_{\Delta \varepsilon }(x)$,%
\begin{equation*}
\mathbb{E}[\Delta \zeta F_{\Delta \varepsilon }(s\Delta \zeta )]=\tfrac{1}{2}%
\mathbb{E}\left[ |\Delta \zeta |\left( F_{\Delta \varepsilon }(s|\Delta
\zeta |)-F_{\Delta \varepsilon }(-s|\Delta \zeta |)\right) \right] =\mathbb{E%
}\left[ |\Delta \zeta |\left( F_{\Delta \varepsilon }(s|\Delta \zeta |)-%
\tfrac{1}{2}\right) \right] \text{,}
\end{equation*}%
which is zero at $s=0$, positive for $s>0$, and increasing in $s$. Hence $%
q(s)=s\,\mathbb{E}[\Delta \zeta F_{\Delta \varepsilon }(s\Delta \zeta )]$ is
zero at $0$ and strictly increasing. For $p$, $f_{\Delta \varepsilon }(sz)$
is strictly decreasing in $s\geq 0$ for each $z\neq 0$; take expectations
over $\Delta \zeta $.
\end{proof}

\textbf{Lemma C3.} \textit{Let }$R(s)\equiv 2(pq)^{\prime }(s)/(-p^{\prime
}(s))$\textit{. Then the marginal return to effort, }$p(s)[v+2q(s)]$\textit{%
, has derivative }$-p^{\prime }(s)[R(s)-v]$\textit{, with }$%
R(0^{+})=4f_{\Delta \varepsilon }(0)^{2}/(-f_{\Delta \varepsilon }^{\prime
\prime }(0))$\textit{. Effort is increasing in }$s$\textit{\ near pure core
training if }$v<R(0^{+})$\textit{, and decreasing in }$s$\textit{\ at pure
idiosyncratic training if }$v>R(\sigma _{\eta })$\textit{; under both, }$%
\lambda _{x}^{o}\in (0,1)$\textit{.}

\begin{proof}[Proof of Lemma C3]
Differentiating $pv+2pq$ gives $p^{\prime }v+2(pq)^{\prime }=-p^{\prime
}[R-v]$, and $-p^{\prime }>0$ since $f_{\Delta \varepsilon }^{\prime }<0$ on 
$(0,\infty )$, so the derivative has the sign of $R-v$. Since $f_{\Delta
\varepsilon }^{\prime }(0)=0$, $f_{\Delta \varepsilon }^{\prime
}(sz)=f_{\Delta \varepsilon }^{\prime \prime }(0)sz+o(s)$ and $F_{\Delta
\varepsilon }(sz)=\frac{1}{2}+f_{\Delta \varepsilon }(0)sz+o(s^{2}) $.
Differentiating under the expectation, with odd moments of $\Delta \zeta $
vanishing and remainders uniform by the bounded second derivative and the
fourth-moment assumption, $p^{\prime }(s)=f_{\Delta \varepsilon }^{\prime
\prime }(0)\mathbb{E}[(\Delta \zeta )^{2}]s+o(s)$, $q(s)=f_{\Delta
\varepsilon }(0)\mathbb{E}[(\Delta \zeta )^{2}]s^{2}+o(s^{2})$, and $%
q^{\prime }(s)=2f_{\Delta \varepsilon }(0)\mathbb{E}[(\Delta \zeta
)^{2}]s+o(s)$. Hence $2(pq)^{\prime }(s)=4f_{\Delta \varepsilon }(0)^{2}%
\mathbb{E}[(\Delta \zeta )^{2}]s+o(s)$, which gives $R(0^{+})$. The two
claims follow from this sign near $0$ and at $\sigma _{\eta } $.
\end{proof}

In the normal case, $R(s)=4\sigma _{\varepsilon }^{2}/(\sqrt{\pi }\sqrt{%
s^{2}+\sigma _{\varepsilon }^{2}})$. Its values at $s=0$ and $s=\sigma
_{\eta }$ are the two bounds in Assumption 2.

\textbf{Lemma C4.} \textit{If }$R$\textit{\ is strictly decreasing on }$%
(0,\sigma _{\eta })$\textit{, then for every }$v\in (R(\sigma _{\eta
}),R(0^{+}))$\textit{\ effort is single-peaked in }$\lambda $\textit{, with
the unique peak }$\lambda _{x}^{o}$\textit{\ increasing in }$v$\textit{.}

\begin{proof}[Proof of Lemma C4]
By Lemma C3, the derivative of the marginal return to effort has the sign of 
$R-v$, which under the hypothesis is positive on $(0,s_{x})$ and negative on 
$(s_{x},\sigma _{\eta })$, where $s_{x}=R^{-1}(v)$ is decreasing in $v$.
Since $s$ is decreasing in $\lambda $, effort is single-peaked in $\lambda $
at $\lambda _{x}^{o}=1-s_{x}/\sigma _{\eta }$, which increases in $v$.
\end{proof}

In the normal case, $R$ is strictly decreasing, so Lemma C4 applies.

Lemmas C2 and C3 are the general content of Lemma 2 and Assumption 2: more
idiosyncratic training makes promotion more informative and the contest less
sensitive to effort, and the effort peak is interior for raises between $%
R(\sigma _{\eta })$ and $R(0^{+})$. Lemma C4 says the peak is unique when
the career incentive gained per unit of prize sensitivity lost diminishes
with dispersion. Single-peakedness underlies Assumption 4, Proposition 1,
and the comparisons in Proposition 4(b)--(c), which place optimal mixes on a
common downward-sloping segment of effort. The thresholds and cost
conditions in the remaining results are computed for the normal case.

\end{document}